%% file: main.tex
\pdfoutput=1
\documentclass[compsoc,conference,a4paper,10pt,times]{IEEEtran}
\IEEEoverridecommandlockouts
\usepackage{cite}

\usepackage{amsmath,amssymb,amsfonts}
\usepackage{algorithmic}
\usepackage{graphicx}
\usepackage{booktabs}
\usepackage{tabularx}
\newcolumntype{L}{>{\raggedright\arraybackslash}X}

\usepackage{float}
\usepackage{textcomp}
\usepackage{bmpsize}
\usepackage[table]{xcolor}
\usepackage{lipsum}
\usepackage{xspace}
\usepackage{xurl}
\usepackage[colorlinks=true,urlcolor=black]{hyperref}
\def\BibTeX{{\rm B\kern-.05em{\sc i\kern-.025em b}\kern-.08em
    T\kern-.1667em\lower.7ex\hbox{E}\kern-.125emX}}

\usepackage{siunitx}
\usepackage{bigdelim}

\usepackage[nameinlink]{cleveref}
\crefname{figure}{Fig.}{Figs.}
\Crefname{figure}{Fig.}{Figs.}
\crefname{table}{Table}{Tables}
\crefname{section}{Section}{Sections}
\Crefname{section}{Section}{Sections}
\crefformat{equation}{(#2#1#3)}
\Crefformat{equation}{Equation~(#2#1#3)}

\DeclareUnicodeCharacter{03B2}{\ensuremath{\beta}}

\begin{document}

\title{Exit Signs: a Deep Dive into the Backhaul Infrastructure of User-Installed Residential Proxies}

\newif\ifanonymous
\anonymousfalse

\ifanonymous
\author{}
\else
\author{
    \IEEEauthorblockN{
        Etienne Khan\IEEEauthorrefmark{1}\IEEEauthorrefmark{2},
        Martijn Heitkönig\IEEEauthorrefmark{2},
        Jeroen van der Ham-de Vos\IEEEauthorrefmark{1},
        Anna Sperotto\IEEEauthorrefmark{1},
        Roland van Rijswijk-Deij\IEEEauthorrefmark{1}
    }
    \IEEEauthorblockA{
    \begin{tabular}{c@{\hspace{2em}}c}
        \IEEEauthorrefmark{1} University of Twente &
        \IEEEauthorrefmark{2} SURF \\
        Enschede, The Netherlands &
        Utrecht, The Netherlands
    \end{tabular}
    \\[0.5em]
    Email: e.khan@utwente.nl
    }
}
\fi

\maketitle

\begin{abstract}
Demand for inconspicuous IP addresses has fueled the growth of residential proxy (RESIP) providers, which relay customer traffic through end-user devices (exits).
By recruiting exits and renting out access, these providers supply the residential addresses behind ad fraud, credential stuffing, large-scale scraping, and other abuse.

Prior work studied these providers from the customer side, by renting and enumerating exits, or from the exit side, by analyzing the traffic relayed by exits.
The backhaul infrastructure, the servers through which exits receive and return customer traffic, has received little attention.
This leaves network operators who carry this traffic without practical signals to detect exits.

We reverse engineer the user-installed exit software of 17 RESIP providers and identify how exits connect to backhaul infrastructure.
We observe different strategies:
ten providers assign backhaul servers on request, five of them only to authenticated clients, and ten split their backhaul by region.

We mimic the behavior of RESIP clients to enumerate backhaul servers and analyze provider-specific X.509 certificates.
Over eight months, we identify 3,900 unique backhaul IP addresses, from which we construct a rolling, provider-specific list for detecting exits from network flow data.
Using this list, we identify RESIP clients contacting backhauls at a large National Research and Education Network (NREN) through flow monitoring.
This reveals exits at about 80\% of connected institutional customers.
Moreover, flows follow weekly and term-time rhythms, suggesting exits reside mostly on personal devices on campuses.
Together with the NREN, we perform a notification campaign towards educational institutions.
Responses from 47 of 72 notified institutions show that a user-installed exit does not imply a knowing user: some exits came bundled with third-party software or spread through synchronized browser profiles.
This finding raises serious questions about the ``user-installed'' aspect of RESIP software and casts doubt on claims from providers that they ethically source exits.
\end{abstract}


\input{sections/introduction.tex}
\input{sections/bg.tex}
\input{sections/resip_clients.tex}
\input{sections/resip_infrastructure.tex}
\input{sections/resip_at_nren.tex}
\input{sections/resip_db_comparison.tex}
\input{sections/ethics.tex}
\input{sections/discussion.tex}
\input{sections/conclusion.tex}
\input{sections/ai_disclosure.tex}

\bibliographystyle{IEEEtran}
\bibliography{ins_and_outs_of_RESIP}

\input{sections/appendices.tex}
\end{document}

%% file: sections/introduction.tex
\section{Introduction}
Residential proxy (RESIP) providers are becoming increasingly popular~\cite{miResidentEvilUnderstanding2019, yangExtensiveStudyResidential2022, chiapponiResidentialIPProxies2023, ResidentialproxyBotnetsDDoS, WantRentInternet2026}.
By relaying traffic through residential end-user devices (exits), the providers' customers can circumvent access controls based on IP reputation or metadata, particularly those restricting traffic from known cloud and commercial hosting providers~\cite{EvadingResidentialProxy}.

Most RESIP providers relay traffic through exits that range from personal computers~\cite{khanFirstLookUserInstalled2024, huangShiningLightTunnel2024}, mobile phones~\cite{miYourPhoneMy2021}, and smart TVs~\cite{LGBanResidential2026} to Android-based streaming devices compromised through supply-chain attacks~\cite{SatoriThreatIntelligence} and infected IoT devices~\cite{AisuruBotnetShifts2025}.
More recent approaches no longer relay traffic: the provider sends crawl tasks, and the exit fetches the pages itself, either in hidden iframes inside the user's browser~\cite{jangDissectingMellowtelBandwidthasaService2026} or in a headless browser driven by the residential client.

\begin{figure}[t]
    \centering
    \includegraphics[width=\columnwidth]{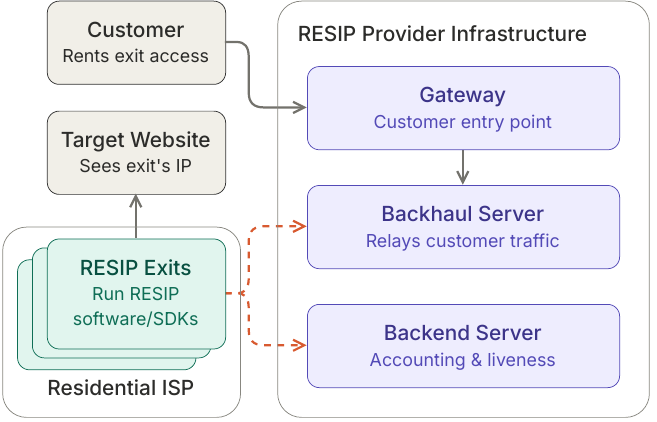}
    \caption{Relay-based RESIP architecture; arrows indicate connection initiation.
        Orange (dashed) links are the signals visible to the residential ISP:
        customer traffic with the backhaul server, and accounting and liveness checks with the backend server.}
    \label{fig:resip-backhaul}
\end{figure}

For network operators whose networks contain RESIP exits, the relayed traffic creates a problem of its own:
RESIP exit traffic can degrade the reputation of their address space and lead to abuse complaints that need to be handled.
In a sample of \num{30000} unsolicited sessions recorded by its honeypots, GreyNoise found that \num{39}\% of distinct source IP addresses belonged to ISP-classified address space~\cite{april2InvisibleArmyResidential}.

To what extent end users knowingly consent to participating in RESIP provider networks varies considerably.
At one extreme, RESIP software is deployed through malware on compromised devices, without the owner's knowledge or consent~\cite{atcpLarva250122026Proxyware2026}.
At the other, users willingly install a RESIP provider's software client. The provider then pays them for sharing their Internet connection; we call such software \textit{user-installed} (\cref{sec:user-installed}).
Between these extremes are RESIP SDKs embedded in otherwise legitimate applications, where users may consent to installing the application without realizing that their Internet connection will be used to relay third-party traffic.

Previous studies of traffic relayed through \textit{user-installed} RESIP exits have identified web scraping and activity consistent with phishing and fraud~\cite{khanFirstLookUserInstalled2024}, as well as spam campaigns~\cite{huangShiningLightTunnel2024}.
Network operators therefore have an interest in identifying RESIP exits in their networks, to investigate potentially unauthorized deployments and, where a concrete threat justifies it, to act on them.
Industry has begun to act against such networks at scale: in 2026, Google and its partners disrupted the IPIDEA proxy network and the XCPE botnet, which had loaded proxy SDKs onto Android set-top boxes~\cite{DisruptingWorldsLargest, ShuttingDoorXCPE}.

To understand how network operators can identify RESIP exits, we first consider how RESIP providers organize their networks and how exits communicate with their infrastructure.
RESIP providers operate command-and-control (C2)-like infrastructure, which we divide into gateway, backhaul, and backend servers (\cref{fig:resip-backhaul}); exits communicate only with the latter two.
RESIP customers connect to a gateway, which hands their requests to a backhaul server.
Backhaul servers relay these requests to exits and forward the corresponding responses.
Backend servers handle accounting and liveness, associating exits with user accounts and monitoring their availability.

Prior work has studied RESIPs from the customer side, by renting exits and recording their addresses~\cite{miResidentEvilUnderstanding2019, miYourPhoneMy2021, yangExtensiveStudyResidential2022, chiapponiResidentialIPProxies2023}, or from the exit side, by running exits and analyzing the traffic they relay~\cite{khanFirstLookUserInstalled2024, huangShiningLightTunnel2024}.
So far, the backhaul has received little attention, and yet backhaul addresses are crucial for detecting RESIP exits, because operators can match them against the flow records they already collect, without deep packet inspection.

Our goal, therefore, is to provide network operators with a current view of the backhaul infrastructure used by user-installed residential proxy providers.
To achieve this, we reverse engineer the software provided by \num{17} RESIP providers and use this to perform an in-depth analysis of their backhaul infrastructure, leading to actionable intelligence for network operators.

In short, we make the following contributions:
\begin{itemize}
    \item We reverse engineer the user-installed exit software of \num{17} RESIP providers and characterize how each discovers its backhaul servers.
    We find that most providers disclose their backhaul infrastructure selectively, revealing it only partially, on request, after authentication, or on a region-specific basis (\cref{sec:clients}).
    
    \item We reproduce back-connect mechanisms from vantage points worldwide to track backhaul infrastructure over eight months, identifying \num{3900} unique backhaul IP addresses.
    From these observations, we construct a rolling per-provider list that enables network operators to detect exits from flow data alone (\cref{sec:enumeration}).
    
    \item We deploy this list at a National Research and Education Network (NREN), where we find exits at about \num{80}\% of customers.
    Flow analysis reveals weekly and term-time rhythms, suggesting exits reside on personal devices on campus.
    
    \item Together with the NREN, we perform a notification campaign that reveals that user-installed software does not imply a knowing user (\cref{sec:nren-measurement}).
    
    \item We compare our results against commercial threat intelligence on RESIPs, finding hundreds of \texttt{/24}s which they do not (\cref{sec:db-comparison}).
    
    \item We make the full set of indicators collected for this study available to researchers and network security teams upon request.
\end{itemize}

We discuss the ethics of our measurements in \cref{sec:ethics} and their implications and limitations in \cref{sec:discussion}.

%% file: sections/bg.tex
\section{Background \& Related Work}
\subsection{User-Installed Residential Proxies}
\label{sec:user-installed}
RESIP providers recruit exits through three channels.
They distribute their own applications, which pay users for sharing their Internet connection, and they pay app developers to embed proxy SDKs in unrelated applications~\cite{miYourPhoneMy2021}.
Exits also run on devices compromised by malware or shipped with backdoored firmware~\cite{SatoriThreatIntelligence, AisuruBotnetShifts2025, ShuttingDoorXCPE}.
Many providers use more than one channel: Google's report on the XCPE botnet, which ran on more than \num{1.3}~million Android set-top boxes, names the SDKs of four of the providers we study (\cref{sec:provider-selection}).

We call exit software from the first channel \textit{user-installed}: software distributed as a standalone application or browser extension whose advertised purpose is to share the user's Internet connection, usually in exchange for compensation.
For this channel, researchers can freely obtain and run the software.
As we discuss later in the paper, this channel shares code and infrastructure with the other two.
An SDK embedded in a third-party application thus contacts the same backhaul as the provider's own client, and the backhaul addresses we recover from user-installed clients identify exits regardless of how they were installed.

The distinction between the three channels concerns how the proxy functionality is distributed, but not whether a particular user understood what they signed up for (\cref{sec:notification}).
On the network, the channels look alike: a backhaul match shows that a device takes part in a RESIP network, but not whether its owner actually installed the software or knows about the proxy, nor whether the device is compromised.

\subsection{Related Work}
\paragraph{\textbf{RESIP Customer Side}}
Most RESIP measurements take the customer's position: researchers rent exits and record their egress addresses to measure the size and distribution of exit pools~\cite{miResidentEvilUnderstanding2019, miYourPhoneMy2021, yangExtensiveStudyResidential2022, chiapponiResidentialIPProxies2023}, which is also how commercial exit databases are built~\cite{IPinfoResidentialProxyProblem}.
Public blocklists list only \SIrange{0.4}{2.2}{\percent} of these exits~\cite{miResidentEvilUnderstanding2019, miYourPhoneMy2021, yangExtensiveStudyResidential2022}, whereas a Chinese security vendor's traffic telemetry linked \SI{80}{\percent} of exits in China to malicious flows, mostly cryptomining~\cite{yangExtensiveStudyResidential2022}.
This view shows which addresses relayed traffic, but not how exits reach the provider.
We instead identify exits by their connections to the provider's backhaul, which a network operator sees in its own flow records regardless of an exit's reputation, and compare the result with commercial exit databases in \cref{sec:db-comparison}.

\paragraph{\textbf{Exit Side}}
Exit-side studies instead run exits and analyze the traffic they relay.
Khan et al.~\cite{khanFirstLookUserInstalled2024} operated eight user-installed RESIP applications for 7.5 months, and Huang et al.~\cite{huangShiningLightTunnel2024} ran three exits in the United States and China and trained classifiers for tunnels and relayed flows.
Huang et al.\ also note that IPRoyal and Honeygain clients query a control server for the current list of gateway servers, which correspond to our backhaul servers.
We recover how the clients of \num{17} providers locate their backhaul and mimic their protocols from vantage points worldwide (\cref{sec:protocol-reimplementation}).

\paragraph{\textbf{Backhaul Infrastructure}}
Two studies located the servers that exits connect to.
Mi et al.~\cite{miResidentEvilUnderstanding2019} found \emph{hidden backend gateways} (what we call backhaul servers) in traffic logs of potentially unwanted programs (PUPs) and in passive DNS, and resolved their domains from multiple locations.
In a study of mobile proxy SDKs, Mi et al.~\cite{miYourPhoneMy2021} expanded one seed domain per provider into a set of gateway domains through passive DNS and used these domains to find Android apps that embed proxy SDKs.
Both approaches start from domain names and find only servers that are published in the DNS.

\paragraph{\textbf{Detection}}
Chiapponi et al.~\cite{chiapponiBADPASSBotsTaking2022} detect requests proxied through RESIP exits on web servers by comparing TCP and TLS round-trip times.
Mi et al.~\cite{miYourPhoneMy2021} pick out an exit's connections to the provider from packet captures: they are long-lived, and the exit sends far more packets over them than it receives, because relayed responses flow back to the provider through them.
Ali et al.~\cite{aliRTTAdversariallyRobust2026} classify these connections and correlate them with the connections the exit relays; they evaluate this on EarnApp traffic, including under adversarial manipulation.
All three approaches need packet-level measurements; the backhaul addresses we uncover in this paper, however, identify exits from the flow records that operators already collect.

While prior work has identified RESIP backhaul infrastructure and exploited the traffic characteristics of backhaul
connections for detection, the mechanisms through which exits discover this infrastructure remain largely unexplored.
Recovering these mechanisms enables network operators to identify RESIP participation through communication with
known backhaul servers, without requiring packet-level measurements or access to end-user devices.

%% file: sections/resip_clients.tex
\section{Reverse Engineering RESIP Clients}
\label{sec:clients}

In this section we detail how we reverse-engineered RESIP clients.
We start by discussing how we selected the \num{17} providers we study (\S\ref{sec:provider-selection}).
Next, we go into the analysis methods we employed for reverse engineering, and highlight findings for specific providers that stand out (\S\ref{sec:client-analysis}).
Finally, based on what we learned from our reverse-engineering efforts, we discuss the architecture of RESIP clients and the associated backhaul infrastructure used by RESIP providers (\S\ref{sec:client-architecture}).

\subsection{Residential Proxy Provider Selection}
\label{sec:provider-selection}

\input{tables/client_corpus.tex}

To identify providers for our measurements, we examined residential proxy sellers for links to applications that reward users for sharing their bandwidth and also searched the web using terms related to sharing or selling bandwidth.
This is consistent with other studies that have adopted a similar approach~\cite{huangShiningLightTunnel2024, khanFirstLookUserInstalled2024}.
These efforts yielded \num{19} software samples from \num{17} RESIP providers.
When we have the option, we prefer Linux or Docker builds rather than restricting ourselves to Windows binaries. This is a purely practical choice: Linux binaries are often easier to instrument for dynamic analysis.
For RESIP providers supporting multiple operating systems and platforms, we confirmed that the Linux and Windows clients use the same backhaul protocol and contact the same infrastructure, so platform choice does not affect the signals we extract.
There are two exceptions to this.
Firstly, Pawns.app disabled its Docker client during our study for reasons it did not state.
We switched to its Windows client, a rewrite that obtains its backhaul differently (\cref{sec:client-analysis}).
Secondly, Grass's browser extension also differs from its desktop client: it connects over an unencrypted WebSocket on port 80 instead of HTTPS on port 443 (\cref{sec:client-analysis}), so we list it as a separate client.
The complete list of analyzed RESIP software can be found in \cref{tab:client-corpus}.

\paragraph{\textbf{Provider Takedowns}}
\label{par:takedown}
Three providers were disrupted during our study.
Packetshare is one of several brands of the IPIDEA proxy network, which Google Threat Intelligence Group (GTIG) and partners disrupted in January~2026~\cite{DisruptingWorldsLargest}.
Because this happened shortly after our analysis began, we exclude Packetshare.
GaGaNode last answered our collectors on 30~October and Traffmonetizer was temporarily unavailable from 3~November to mid-November 2026.
Both providers' SDKs were among the modules that the XCPE backdoor loaded onto more than \num{1.3}~million Android set-top boxes, and both providers' domains are listed among the indicators of GTIG's action against that botnet and its affiliate modules in late October 2026~\cite{ShuttingDoorXCPE}.
The same report also names SDKs of Honeygain and EarnFM, which continue to operate.
We collected information on GaGaNode's and Traffmonetizer's backhaul infrastructure starting in May and April 2026, respectively, so we retain both in our corpus.

\subsection{Static and Dynamic Analysis}
\label{sec:client-analysis}

We reverse-engineered all \num{19} clients listed in \cref{tab:client-corpus}.
We first perform dynamic analysis of each client to identify how clients connect to backhaul infrastructure.
We then confirm this behavior with static analysis.
Below we limit ourselves to a high-level discussion of our approach and main findings; we consider a detailed discussion of the reverse-engineering techniques employed out of scope.
Where pertinent, we highlight specific cases where the behavior of a particular provider stands out.

\paragraph{\textbf{Dynamic Analysis}}
Our dynamic analysis harness consists of three virtual machines (VMs): a router and two client VMs running Windows and Linux.
The client VMs reach the Internet only through a \texttt{mitmproxy} instance on the router, which intercepts their TLS connections.
Running a RESIP client in this harness reveals the domains it contacts and the backend API paths it calls, and gives us a first model of its login and backhaul discovery procedure, which we then confirm statically.
Some providers refused or throttled login attempts from our lab environment.
In such cases, the router VM forwards all traffic through geographically diverse eduVPN instances~\cite{ParticipantsEduVPN2019}.
Since eduVPN instances belong to academic institutions, they are rarely flagged as commercial hosting or VPN in IP metadata databases.
Clients that ship their own trust store, such as the Rust clients, reject the interception certificate; for these, we patched certificate verification out of the binary.

\paragraph{\textbf{Static Analysis}}
Static analysis confirms that the behavior we observe dynamically is complete, rather than the outcome of randomized server selection or of properties of our lab environment.
We therefore trace code paths that lead to a backhaul connection.

Three providers stand out in our analysis; we discuss these in more detail below.

\paragraph{\textit{Pawns.app}}
Pawns.app appears twice in \cref{tab:client-corpus} because its Docker and Windows clients are separate code bases that use different backhaul protocols.
Both obtain their backhaul from an authenticated API, but from different endpoints.
The Docker client requests an SSH endpoint and relays traffic through a reverse SSH tunnel.
The Windows client is a rewrite: a bootstrap API assigns it a single relay, and all control messages and relayed traffic pass over one WebSocket connection to that relay on port \num{443}.

\paragraph{\textit{UpRock}}
Static analysis also showed that UpRock does not relay customer connections at all.
Its server assigns crawl tasks, and the client carries them out itself, either as a plain HTTP request or in a headless instance of the Chrome, Chromium, or Edge browser installed on the device, which it drives through the Rod automation library.
The client applies the go-rod/stealth evasions, which hide the usual signs of a headless browser from the target site.
Browser tasks can run and inject JavaScript, emulate other devices and locations, and return screenshots, page content, and cookies.
Jang et al.~\cite{jangDissectingMellowtelBandwidthasaService2026} describe a similar task-dispatch model for Mellowtel, an SDK for browser extensions that receives crawl tasks over a WebSocket and loads the target pages in hidden \textit{iframes} inside the user's own browser.
Similar to Jang et al., we distinguish this from a relay, in which the customer chooses the destination and protocol of each connection; UpRock moves the model out of the user's browser into a standalone client that drives a separate headless browser, and extends it from fetching pages to interacting with them.
As with a relay, target sites see the exit's residential address, and an UpRock exit is visible on the network only through its connections to UpRock's task server.

\paragraph{\textit{Grass}}
Our flow data analysis (\S\ref{sec:nren-measurement}) led us to the browser extension version of this provider: at the NREN, \num{95.8}\% of Grass's backhaul traffic used port 80, which the desktop client never uses. 
The desktop client opens an HTTPS connection to the bare IP address of a backhaul server, authenticates with a token from its signed check-in, and serves relayed requests as HTTP/2 streams over that connection.
The Grass Lite Node extension for Chrome (version 7.5.2, about one million users in August 2026) obtains a backhaul address and token through the same signed check-in, but then opens an unencrypted WebSocket, which defaults to port 80.
Grass's backhaul servers present a certificate issued to \texttt{localhost}, which the native clients accept but no browser accepts for a connection to an IP address, and the browser's WebSocket API gives an extension no way to override that check.

\subsection{RESIP Client and Backhaul Architecture}
\label{sec:client-architecture}

Before a RESIP client can relay traffic, it has to discover and then connect to a backhaul server.
RESIP providers use two different methods for this: \emph{static hostnames} (DNS) and \emph{server-side assignments} through an API (\cref{tab:client-corpus}, column ``Discovery'').

\textbf{Static hostnames.}
The client contains preconfigured endpoint hostnames, which it resolves through DNS before connecting.
Although the hostnames are fixed in the client, their associated IP addresses may change over time or differ across resolver locations.
We collect the DNS answers for these hostnames to identify the endpoint addresses advertised at measurement time.

\textbf{Server-side assignment.}
The client contacts a backend API that returns one or more backhaul endpoints.
We observe three forms of this exchange.

\begin{enumerate}
	\item \emph{Custom TCP protocols} -- The client retrieves endpoints from a bootstrap server using a provider-specific binary protocol over unencrypted TCP.
	\item \emph{Unauthenticated HTTP requests} -- The client retrieves endpoint assignments from an API without supplying credentials.
	\item \emph{Authenticated HTTP requests} -- The client supplies credentials, an authentication token, or a cryptographic signature to obtain endpoint assignments from an API.
\end{enumerate}

As an illustrative example of how RESIP providers assign backhaul servers to clients, we take a brief look at EarnApp.
The client first connects to a signaling server (\texttt{proxyjs.brdtnet.com} or \texttt{proxyjs.bright-sdk.com}, on port 443 or 7010), which manages the session but relays no traffic.
The signaling server assigns the client three backhaul servers.
For each, the client opens a WebSocket on port 443 with the server name \texttt{<ip>.brdtnet.com}.
In case of a failing connection, it falls back to \texttt{<ip>.brd-cdn.com} on ports 443 and 7010.
Over this connection, the backhaul server tells the client which connections to relay on behalf of RESIP customers.
The client validates the backhaul servers' certificates against the public CA store, including the hostname, so every backhaul server has to present a certificate for \texttt{*.brdtnet.com}.

The backend assigns backhaul servers only to clients that connect from a residential address, and it keeps returning \textbf{the same} three servers to a given source address for at least \num{16} hours, even when the client presents a new random identifier.
As a consequence, enumerating backhaul infrastructure as described in \cref{sec:enumeration} is not possible without a large pool of fresh residential IPs to connect from.

%% file: tables/client_corpus.tex
\begin{table}[t]
    \centering
    \caption{Client corpus used in this study.
        Backhaul ports are TCP unless marked UDP.
        \textsuperscript{$\dagger$}provider stopped operating during our study (see \S\ref{par:takedown}).}
    \label{tab:client-corpus}
    \footnotesize
    \setlength{\aboverulesep}{0pt}
    \setlength{\belowrulesep}{0pt}
    \setlength{\tabcolsep}{3pt}
    \renewcommand{\arraystretch}{1.2}
    \newlength{\corpusnamewidth}
    \settowidth{\corpusnamewidth}{\shortstack{Traffmonetizer\textsuperscript{\dag}\\ProxyBase.xyz\\(ByteBenefit)\\PacketStream}}
    \newlength{\corpusvtwidth}
    \settowidth{\corpusvtwidth}{\shortstack{Rust 1.96.1\\Go 1.23.12\\JavaScript\\TypeScript\\1.665.73}}
    \newlength{\corpusdiscwidth}
    \settowidth{\corpusdiscwidth}{\shortstack{Discovery\\Auth.\ API}}
    \rowcolors{2}{white}{black!4}
    \begin{tabularx}{\columnwidth}{p{\corpusnamewidth} X X X X}
        \toprule
        \rowcolor{black!10}
        Provider\newline (client) & Version\newline Toolchain & Platform & Discovery & Backhaul\newline port(s) \\
        \midrule
        AntGain                & 1.1.4\newline    Rust 1.99.0 & Linux & Auth.\ API & UDP~8443 \\
        BrightData\newline (EarnApp) & 1.665.73\newline JavaScript  & Linux & API\newline Geo & 443, 7010 \\
        CashRaven              & 4.1.3\newline    Rust 1.97.1 & Linux & DNS\newline Geo & 9000 \\
        EarnFM                 & 0.1.1\newline    Go 1.23.12  & Docker & DNS\newline Geo & 8443 \\
        GaGaNode\textsuperscript{\dag} & 0.0.600\newline  Go 1.22.1   & Linux & TCP & 9090 \\
        Grass                  & 7.6.0\newline    Rust 1.96.1 & Linux & Auth.\ API & 443 \\
        Grass\newline (Lite Node) & 7.5.2\newline JavaScript  & Browser\newline extension & Auth.\ API & 80 \\
        Honeygain              & 0.9.0\newline    C++         & Docker & DNS\newline Geo & UDP 5000,~5001 \\
        Infatica\newline (ByteBenefit) & 1.0.2\newline    Go 1.24.1   & Windows & TCP\newline Geo & 8886 \\
        Massive                & 0.20.1\newline   C++         & Windows & Auth.\ API\newline Geo & 8018 \\
        PacketStream           & 2.4.1\newline    Go 1.21.7   & Docker & DNS & 30944, 30946 \\
        Passive App            & 1.0.15\newline   Go 1.23.5   & Windows & API & 443\newline UDP~443 \\
        Pawns.app              & 0.36.3\newline   Go $\geq$1.25 & Docker & Auth.\ API\newline Geo & 22, 443 \\
        Pawns.app              & 2.0.0\newline    Go 1.24.5   & Windows & Auth.\ API\newline Geo & 443 \\
        ProxyBase.xyz          & 0.1.60\newline   Rust        & Linux & DNS & 443 \\
        Proxyrack              & 1.0.16\newline   JavaScript  & Windows & DNS & 443 \\
        Repocket               & 1.3.6\newline    TypeScript  & Linux & Auth.\ API\newline Geo & 7070--7079, 9072--9091 \\
        Traffmonetizer         & 1.3.3\newline    Rust 1.91.1 & Docker & API\newline Geo & 80, 769 \\
        UpRock                 & 0.0.38\newline   Go 1.26.5   & Linux & DNS\newline Geo & 443 \\
        \bottomrule
        \rowcolor{white}
        \multicolumn{5}{l}{\vspace{-0.5em}} \\
        \toprule
        \rowcolor{white}
        \multicolumn{5}{l}{Backhaul discovery methods:} \\
        \midrule
        \rowcolor{black!10}
        API & \multicolumn{4}{l}{Unauthenticated HTTP request} \\
        Auth.\ API & \multicolumn{4}{l}{Authenticated HTTP request} \\
        \rowcolor{black!10}
        DNS & \multicolumn{4}{l}{Hard-coded hostnames in the proxy binary} \\
        Geo & \multicolumn{4}{l}{Backhaul split into geographically distinct regions} \\
        \bottomrule
    \end{tabularx}
\end{table}

%% file: sections/resip_infrastructure.tex
\section{Enumerating Backhaul Infrastructure}
\label{sec:enumeration}

Using what we learned from reverse engineering the user-installed RESIP software for our corpus of providers, we now turn to mapping this infrastructure.
First, we outline how we enumerate backhaul IP addresses by mimicking client behaviour (\S\ref{sec:protocol-reimplementation}).
Then, we provide an analysis of the backhaul infrastructure we uncovered, focusing on geographic distribution, networks the backhaul infrastructure is operated in and the lifecycle of backhaul IP addresses (\S\ref{sec:infrastructure}).
Finally, we construct a list of backhaul IP addresses that can be used by network operators to identify RESIP traffic on their networks (\S\ref{sec:backhaul_list}).

\subsection{Mapping Backhaul Infrastructure}
\label{sec:protocol-reimplementation}

The discovery mechanism (\cref{sec:client-architecture}) determines how we collect a provider's backhaul addresses, and how much control the provider has over which addresses a RESIP software client sees.
For static hostnames, we resolve the configured names.
In all other cases, we have reverse-engineered the API used by the client and issue requests directly to the RESIP provider's infrastructure.
Specifically, for unauthenticated APIs, we issue the corresponding HTTP requests.
For the two providers using custom TCP protocols, we reproduce their binary endpoint-discovery requests, including a client-generated identifier.
For authenticated APIs, we reproduce the authentication exchange and the accompanying client metadata.
Only Grass requires every request to be cryptographically signed, so we reverse-engineered and reconstructed the signing procedure from its binary.

When mapping a provider's infrastructure, we have one key challenge: knowing whether a mapping we create of a provider's backhaul infrastructure is complete.
A provider may return different answers depending on the client's location, through location-aware DNS or region-aware assignment, and may assign backhaul servers per account or client identifier, so that no single client sees the whole pool.
Bright Data, for example, returns the same three backhaul servers to every client behind a given source address for at least \num{16} hours, even to a client with a new identifier (\cref{sec:client-architecture}).

While we cannot ever be sure a mapping is complete, as we do not have insight into the assignment mechanisms used by providers to assign backhaul IPs to clients, we do take steps to ensure we are as complete as reasonably possible.
In order to do this, we make use of distributed vantage points, and for one specific provider, Bright Data, we additionally make use of certificate-based discovery.
We discuss both in more detail below.

\paragraph{\textbf{Distributed Vantage Points}}
To cover location-dependent answers, we resolve static hostnames from Globalping probes worldwide.
For every continent we randomly select 5 probes from countries belonging to that continent.
Some probes returned bogus answers such as \texttt{0.0.0.0}, most likely because their local resolver filters domains it considers malicious.
We therefore instruct every probe to resolve through Google Public DNS (\texttt{8.8.8.8}), which forwards the EDNS Client Subnet option, so that authoritative servers still see the probe's location.

Globalping also supports HTTP GET measurements toward arbitrary targets (response bodies are truncated at \num{10}\,KB), so we also send GET-based discovery from the same probes.
For POST-based discovery we instrumented a helper script, making use of geographically distributed nodes such as eduVPN.

\paragraph{\textbf{Certificate-based Discovery}}
Bright Data assigns backhaul servers only to residential addresses and keeps each assignment sticky (\cref{sec:client-architecture}), so repeated requests from our vantage points cannot enumerate its pool.
We therefore identify its backhaul servers by the TLS certificate the backhaul servers present.
We then query Censys for hosts that serve a certificate with the Common Name \texttt{*.brdtnet.com} on ports 443 and 7010~\cite{durumericSearchEngineBacked2015}.
We confirmed the results non-exhaustively by querying the backend through multiple eduVPN nodes.

\subsection{Backhaul Infrastructure}
\label{sec:infrastructure}

\input{tables/provider_country_table.tex}

We collected data between 28~March and 30~November 2026. Our collection yielded \num{3900} unique backhaul IPs
spanning \num{15} countries (\cref{tab:backhaul-country-provider}).
Collection started at different times per provider: on 28~March for Honeygain and Pawns.app (on 8~June for Pawns.app's Windows client);
between 1 and 4~April for Bright Data, EarnFM, Infatica, PacketStream, and Proxyrack; between 12 and 23~April for Grass, Passive App, Traffmonetizer, and UpRock; in mid-May for AntGain and GaGaNode; in early September for CashRaven, Massive, and Repocket; and on 5~November for ProxyBase.
GaGaNode and Traffmonetizer stopped returning addresses after 30~October and 3~November, respectively, when both providers ceased operating (\cref{sec:provider-selection}).
However, several days later Traffmonetizer relaunched its operations under new domain names and our backhaul collection continued.
Bright Data alone accounted for \num{2143} addresses, more than the other \num{16} providers combined.
At the other end of the range, we observed only three addresses for AntGain and one for ProxyBase.

\begin{figure}[t]
    \centering
    \includegraphics[width=\columnwidth]{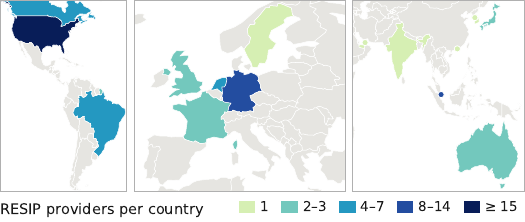}
    \caption{Geographical distribution of RESIP backhaul infrastructure.}
    \label{fig:country-dist}
\end{figure}

\paragraph{\textbf{Geographic distribution}}
The observed backhaul infrastructure is unevenly distributed geographically (\cref{fig:country-dist}).
All but one of the \num{17} providers have backhaul infrastructure in North America: \num{15} in the United States and one additional provider in Canada.
The exception is GaGaNode, whose observed backhaul infrastructure was located exclusively in Hong Kong.
Germany and Singapore are the most common backhaul locations in Europe and Asia, respectively, each hosting infrastructure for eight of the providers.
We observed backhaul infrastructure in Oceania for only two providers, and we observed none in Africa.
Backhaul is far more concentrated than the exits it serves: the United States, Singapore, and Germany host \num{74.4}\% of the addresses, whereas the exits of RESIP providers lie in more than \num{200} countries~\cite{miResidentEvilUnderstanding2019}.
The ten providers that split their backhaul by region (\cref{tab:client-corpus}) each have backhaul on at least two continents, while the other seven keep theirs on a single continent, mostly in the United States.
Exits of these seven connect to the same pool of backhaul servers wherever they are; all Grass backhaul we observed is in the United States, so Grass exits worldwide relay every request through US servers.

A likely reason for regional backhaul is latency.
Every relayed request detours from the customer through the provider's gateway and backhaul to the exit, and the added round-trip time is large enough for target servers to detect proxied connections~\cite{chiapponiBADPASSBotsTaking2022}.
Backhaul in several regions lets a provider keep this detour short when customer and exit are in the same region.
Rayobyte shortens it from the customer side: it advises customers to run their scrapers in Singapore or near the US east coast~\cite{RayobyteEntryPoints2026}; Singapore and the United States are the two countries that host all of CashRaven's backhaul (\cref{sec:nren-prevalence}).
For enumeration, the regional split means that a collector in one region sees only part of a provider's backhaul, which is why we collect from vantage points worldwide (\cref{sec:protocol-reimplementation}).

\paragraph{\textbf{Hosting Networks}}
The \num{3900} addresses reside in \num{31} autonomous systems operated by \num{24} organizations (\cref{tab:backhaul-as-provider-appendix} in the appendix).
Three organizations host the bulk of the backhaul IP addresses:

The Constant Company (Vultr, \num{1401} addresses), DigitalOcean (\num{835}) and Datacamp (\num{534}) together host \num{71}\% of all backhaul IPs.
Much of this concentration is due to Bright Data, whose pool is hosted entirely with The Constant Company (65\%), DigitalOcean (31\%) and Amazon (4\%).
The smaller backhaul IP pools also show signs of concentration.
Seven RESIP providers use a single hosting organization, nine use two or three, and only Pawns spreads its \num{30} addresses over eight organizations.
Honeygain keeps \num{86}\% of its addresses at Datacamp, and CashRaven divides its pool between Zenlayer (\num{51}\%), DigitalOcean (\num{31}\%) and Blazing SEO (\num{18}\%).

Nearly all of these organizations are general-purpose cloud and dedicated-server hosters, and several serve more than one RESIP provider: Hetzner and OVH host five each, DigitalOcean and Datacamp three each.
Their address space also serves unrelated customers, so an operator cannot block these networks as a whole. The backhaul list we build in \S\ref{sec:backhaul_list} therefore lists individual addresses.

Two networks seem related to the RESIP providers themselves.
All \num{249} Grass backhaul addresses are announced by AS23511, which is registered to Grass DataCo BVI Ltd.; Grass is the only provider that appears to operate its own network directly.
CashRaven's \num{92} addresses at Blazing SEO (AS397630) lie in the network of its parent company, Rayobyte (\cref{sec:nren-prevalence}), which traded as Blazing SEO until 2022~\cite{RayobyteFormerlyBlazing}.

\begin{figure*}[t]
    \centering
    \includegraphics[width=\textwidth]{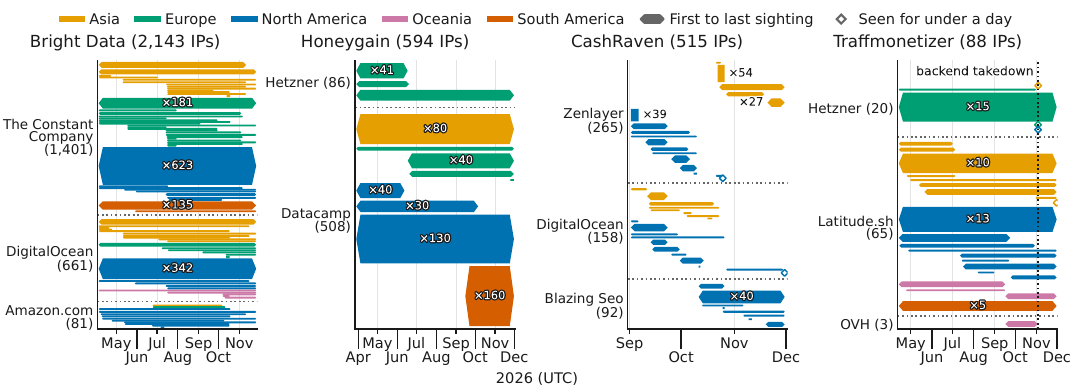}
    \caption{Observed lifetime of backhaul IP addresses for four providers, grouped by hosting organization (number of addresses in parentheses).
        Each bar spans an address's first to last sighting; diamonds mark addresses seen for less than a day.
        A bar labelled $\times N$ stands for $N$ addresses with the same span.
        Colour indicates the continent the address is located in. IPs first and last seen within a \num{14}-day window are grouped.}
    \label{fig:sightings-spans}
\end{figure*}

\paragraph{\textbf{Address Lifetime}}
The backhaul IP pools for most providers show little change over time.
For \num{12} of the \num{17} providers, a typical week shares at least \num{99}\% of its addresses with the week before, including the two largest, Bright Data and Honeygain.
We measure this \emph{weekly overlap} as the number of addresses seen in both of two consecutive weeks divided by the number seen in either.
We compare only weeks in which collection returned addresses on all seven days, and report the median over a provider's pairs of consecutive weeks.
Of the \num{3900} backhaul addresses, we observed \num{2997} at least once in November 2026.
\cref{fig:sightings-spans} shows how long the addresses of the three largest backhaul IP pools remain in use, together with those of Traffmonetizer; \cref{fig:all-provider-sightings} in the appendix shows all \num{17} providers.
Traffmonetizer's backend stopped responding in early November \cite{ShuttingDoorXCPE}, but only a few days later its backend infrastructure reappeared with two new top-level domains (TLDs).
We adapted our collection methodology to include the new backends and
as \cref{fig:sightings-spans} shows, 
the backhaul infrastructure largely remains intact.

Providers change backhaul pools in one of three ways.

\emph{Long-lived pools.}
Most providers keep their backhaul addresses for months, and add or retire addresses one at a time or in small groups.
Bright Data's addresses have a median observed lifetime of \num{235} days, and \num{1567} of its \num{2143} addresses (73\%) were seen in both the first and the last week of collection.
Its pool grows and shrinks rather than rotating: it added \num{154} addresses between 14 and 16~July 2026, and retired \num{124} Singaporean addresses between 11 and 16 November without replacing them.

\emph{Swaps.}
Honeygain, EarnFM and PacketStream leave their pools unchanged for weeks (median weekly overlap 100\%) and then swap a block of addresses: they retire the block and bring a block of about the same size into use on the same day, often at a different hosting organization.
On 17 and 19~June 2026, Honeygain retired \num{57} German addresses at Hetzner and brought \num{56} German addresses at Datacamp into use on the same two days.
Between 19~June and 7~July, EarnFM replaced \num{36} of its Hetzner addresses with addresses at Servers.com and Novoserve in five swaps of six or twelve addresses, and on 29 and 30~August PacketStream replaced all eight of its addresses.
Not every change is a swap: Honeygain actively increased its geographical backhaul presence in South America, when \num{160} Brazilian addresses appeared at once on 15~September.

\emph{Short-lived addresses.}
CashRaven and GaGaNode use most of their addresses for only days.
CashRaven's addresses have a median observed lifetime of six days: \num{366} of its \num{515} addresses were in use for less than two weeks, and only \num{104} were still in use in the last week of collection (median weekly overlap 61\%).
GaGaNode (\num{12} days, 67\%) behaved similarly.

\subsection{Backhaul List}
\label{sec:backhaul_list}

In order to create actionable intelligence for network operators, we decided to construct a list of backhaul IPs. 
Backhaul addresses regularly change over time (\cref{fig:sightings-spans}), so a list collected once goes stale.
We therefore repeat the collection of \cref{sec:protocol-reimplementation} at least daily, and maintain a rolling seven-day backhaul list per provider: an address is listed at time $t$ if any collection run in the seven days before $t$ returned it.
Answers outside the public address space, such as the \texttt{0.0.0.0} returned by filtering DNS resolvers, are discarded during collection.
The window bridges short absences, when an address is missing from some answers because of DNS round-robin, a failed run or an unavailable probe, and drops an address a week after the provider stops handing it out.

\paragraph{\textbf{Shared Addresses}}
Each collector labels the endpoints it queries by role (as defined in \cref{fig:resip-backhaul}).
\emph{Backend} endpoints serve the provider's API, accounts and updates, and \emph{backhaul} endpoints relay customer traffic. 
Users of our list should match only backhaul addresses: backend APIs commonly sit behind content delivery networks, where matching would flag unrelated traffic.

Honeygain (\texttt{api.honeygain.com}), EarnFM (\texttt{api.earn.fm}) and Grass (\texttt{director.grass.io}) place their API hosts behind Cloudflare, for example, whereas none of the \num{3900} backhaul addresses resides in a CDN or reverse-proxy network.

%% file: tables/provider_country_table.tex
\begin{table}[t]
\centering
\caption{Distinct Backhaul IPs by Country and RESIP Provider}
\label{tab:backhaul-country-provider}
\scriptsize
\setlength{\aboverulesep}{0pt}
\setlength{\belowrulesep}{0pt}
\renewcommand{\arraystretch}{1.2}
\def\providercountrywidth{0pt}
\def\providercountrydash{\noalign{\hbox to \providercountrywidth{\color{black!45}%
  \cleaders\hbox to 2pt{\hss\vrule height 0.4pt width 1pt\hss}\hfill}}}
\def\providercountryrows{
\toprule
\rowcolor{black!10}
\rotatebox{90}{Country\hspace{3pt}} & \rotatebox{90}{Bright Data\hspace{3pt}} & \rotatebox{90}{Honeygain\hspace{3pt}} & \rotatebox{90}{CashRaven\hspace{3pt}} & \rotatebox{90}{Grass\hspace{3pt}} & \rotatebox{90}{EarnFM\hspace{3pt}} & \rotatebox{90}{Traffmonetizer\hspace{3pt}} & \rotatebox{90}{Infatica\hspace{3pt}} & \rotatebox{90}{Pawns\hspace{3pt}} & \rotatebox{90}{GaGaNode\hspace{3pt}} & \rotatebox{90}{Repocket\hspace{3pt}} & \rotatebox{90}{PacketStream\hspace{3pt}} & \rotatebox{90}{ProxyRack\hspace{3pt}} & \rotatebox{90}{Massive\hspace{3pt}} & \rotatebox{90}{UpRock\hspace{3pt}} & \rotatebox{90}{PassiveApp\hspace{3pt}} & \rotatebox{90}{AntGain\hspace{3pt}} & \rotatebox{90}{ProxyBase\hspace{3pt}} & \rotatebox{90}{Total\hspace{3pt}} \\
\midrule
US & 1,128 & 120 & 347 & 249 & 94 & 31 & 21 & 7 &  & 18 & 16 & 13 & 4 & 1 & 4 & 1 &  & 2,054 \\
\rowcolor{black!4}CA & 40 & 80 &  &  &  &  &  & 1 &  &  &  &  &  &  &  & 2 & 1 & 124 \\
\providercountrydash
SG & 220 & 80 & 168 &  &  & 17 &  & 8 &  & 1 &  &  & 3 & 1 &  &  &  & 498 \\
\rowcolor{black!4}IN & 113 &  &  &  &  &  &  &  &  &  &  &  &  &  &  &  &  & 113 \\
KR & 40 &  &  &  &  &  &  &  &  &  &  &  &  &  &  &  &  & 40 \\
\rowcolor{black!4}JP & 25 &  &  &  &  & 8 & 5 &  &  &  &  &  &  &  &  &  &  & 38 \\
HK &  &  &  &  &  &  &  &  & 24 &  &  &  &  &  &  &  &  & 24 \\
\rowcolor{black!4}AE &  &  &  &  &  &  &  & 1 &  &  &  &  &  &  &  &  &  & 1 \\
\providercountrydash
DE & 135 & 154 &  &  & 27 & 17 &  & 8 &  & 2 &  &  & 3 & 2 &  &  &  & 348 \\
\rowcolor{black!4}NL & 75 &  &  &  & 12 &  & 21 & 2 &  &  &  &  &  &  &  &  &  & 110 \\
FR & 74 &  &  &  &  &  &  &  &  & 1 &  &  &  &  &  &  &  & 75 \\
\rowcolor{black!4}SE & 68 &  &  &  &  &  &  &  &  &  &  &  &  &  &  &  &  & 68 \\
GB & 60 &  &  &  &  &  &  & 1 &  &  &  &  &  & 1 &  &  &  & 62 \\
\providercountrydash
BR & 140 & 160 &  &  &  & 5 &  & 2 &  & 1 &  &  & 2 &  &  &  &  & 310 \\
\providercountrydash
AU & 25 &  &  &  &  & 10 &  &  &  &  &  &  &  &  &  &  &  & 35 \\
\midrule
\textbf{Total} & 2,143 & 594 & 515 & 249 & 133 & 88 & 47 & 30 & 24 & 23 & 16 & 13 & 12 & 5 & 4 & 3 & 1 & \textbf{3,900} \\
\bottomrule
}
\setlength{\tabcolsep}{0pt}
\sbox0{\begin{tabular}{l *{17}{r} r}\providercountryrows\end{tabular}}
\setlength{\tabcolsep}{\dimexpr(\columnwidth-\wd0)/38\relax}
\ifdim\tabcolsep>3pt\relax\setlength{\tabcolsep}{3pt}\fi
\ifdim\tabcolsep<0pt\relax\setlength{\tabcolsep}{0pt}\fi
\edef\providercountrywidth{\the\dimexpr\wd0+38\tabcolsep\relax}
\begin{tabular}{l *{17}{r} r}\providercountryrows\end{tabular}
\par\vspace{3pt}
\begin{minipage}{\columnwidth}
\scriptsize\raggedright
17 providers; 15 countries, grouped by continent: North America, Asia, Europe, South America, Oceania. Country codes follow ISO 3166-1; empty cells mean no IPs. Each IP counts once per provider after filtering. Pawns captures are merged.
\end{minipage}
\end{table}

%% file: sections/resip_at_nren.tex
\section{Detecting Exits at an NREN}
\label{sec:nren-measurement}

\subsection{Vantage Point and Data}
\label{sec:nren-data}

We apply our backhaul list from \S\ref{sec:backhaul_list}
to flow data from an operational access network.
We partnered with a large National Research and Education Network (NREN), which connects around \num{180} institutional customers to the Internet.
The NREN's customers come from various sectors, ranging from universities and universities of applied sciences to student housing, vocational schools and teaching hospitals, as well as research institutes and libraries.
Every customer has autonomy in the design of its network, but the NREN's core routers maintain visibility of ingress and egress traffic.
Visibility here is defined as having access to exported flow records from the core routers, with a sampling resolution of \num{1}-in-\num{1000} packets.
We analyze flow records collected between 15~July and 27~November 2026, covering the NREN's own AS and all ASes that use it as their upstream provider.
Due to the routers' packet sampling rate, an exit that relays little traffic (e.g., only keepalives) may produce no sampled record during a day; the counts we report are therefore lower bounds, biased toward exits relaying more traffic.

To protect user and institutional privacy, we use a two-step approach that consists of data minimization followed by data anonymization, before applying a final filter to match the RESIP provider's software behavior.
It is the NREN's policy to automatically discard any flow record older than 90 days.
There are, however, exceptions to this rule; flow records can be kept for a longer amount of time when they aid in developing mitigation strategies against aggressive scanning and DDoS attacks.
We have received permission to store the anonymized subset of flow records for this paper for a longer time period than \num{90} days, to better understand the RESIP phenomenon (\cref{sec:ethics}).

\paragraph{\textbf{Data Minimization}}
As a first step, each exported flow record from the core routers towards the flow collector has its source and destination IP addresses compared against our backhaul list (\cref{sec:backhaul_list}) and only matching records are sent on to the second step.
Whenever we add a new RESIP provider's backhaul servers to our list, we are able to go back within the NREN's \num{90}-day rolling flow data to forward previously missed flow records to the second stage.

Backfilled flows are matched against the most recent \num{7}-day snapshot of the backhaul list so addresses that have since left a provider's pool are not matched retroactively.
This guards against addresses that \emph{left} a pool, but not against addresses that \emph{joined} recently and served something unrelated at the time of the flow (cloud addresses getting reassigned).

\paragraph{\textbf{Anonymization}}
In the second stage we perform anonymization.
Each flow arriving at the second stage has its network mask generalized to a \texttt{/24} prefix in the case of IPv4 and to \texttt{/64} in the case of IPv6.
We note that the NREN's computer emergency response team (CERT) acts independently of the authors and can access any records (incl. \texttt{/32}s) for the purpose of notifying institutions, which we discuss later in \cref{sec:notification}.

\begin{table}[t]
    \centering
    \caption{Honeygain backhaul traffic by protocol and server port, 15 July--27 November 2026. `Other' groups unexpected ports within each protocol. Percentages give each row's share of sampled Honeygain flows or estimated volume, respectively. Volume estimates compensate for \num{1}-in-\num{1000} sampling.}
    \label{tab:hg-backhaul-protocol-ports}
    \footnotesize
    \setlength{\aboverulesep}{0pt}
    \setlength{\belowrulesep}{0pt}
    \setlength{\tabcolsep}{3pt}
    \renewcommand{\arraystretch}{1.2}
    \rowcolors{2}{white}{black!4}
    \begin{tabularx}{\columnwidth}{llr>{\raggedleft\arraybackslash}X}
        \toprule
        \rowcolor{black!10}
        Protocol & Server port & Flows (share) & Est. volume (share) \\
        \midrule
        UDP  & 5000/5001 & 2,290,469 (99.939\%) & 3.00~TB (99.9952\%) \\
        ICMP & ---       & 720 (0.031\%)        & 79.59~MB (0.0026\%) \\
        TCP  & Other     & 196 (0.009\%)        & 11.64~MB (0.0004\%) \\
        UDP  & Other     & 484 (0.021\%)        & 52.92~MB (0.0018\%) \\
        \bottomrule
    \end{tabularx}
\end{table}

\paragraph{\textbf{Behavior Filtering}}
At this stage we remove all flows which cannot be explained as consistent with the protocols and ports uncovered in \cref{sec:client-analysis}.
From our dynamic analysis we know which ports each RESIP provider uses to accept incoming connections at their backhaul infrastructure (\cref{tab:client-corpus}).
Consequently, we drop any flow from our analysis which deviates from those ports.
Additionally, we drop flows for other protocols, e.g., \texttt{ICMP}.
We see virtually every flow adhering to our expected behavior with only a few exceptions, which we interpret as a validation of our RESIP software analysis.

As an illustrative example, consider flow records we identified for Honeygain.
\cref{tab:hg-backhaul-protocol-ports} shows sampled records matching Honeygain backhaul addresses: \num{99.94}\% used the UDP ports observed during client analysis and accounted for \num{99.99}\% of estimated traffic volume.
We partially attribute traffic towards unexpected ports on the backhaul servers to Internet-wide scans originating at research labs of different universities.

In general, across \num{16} of the \num{17} providers, \num{93.48}\%--\num{100.00}\% of sampled records and over \num{96.96}\% of estimated traffic volume used the expected protocol and port.
CashRaven forms an exception, with only \num{65.31}\% of sampled packets and \num{83.32}\% of observed bytes reaching the expected port.
A preliminary analysis suggests that the low amount of traffic tunneled via CashRaven might be responsible for skewing these results.

We note one exception, where analyzing flows that deviated from the expected ports actually led to uncovering additional behavior.
Initially, we only identified port \num{443} as being used by the desktop client for Grass.
However, while analyzing flows for Grass backhaul IPs, \num{91.3}\% of Grass's sampled records
used port \num{80}, which no client we had analyzed at the time could explain.
Deeper analysis revealed port \num{80} was being used by Grass's browser extension, which we were previously unaware of.
This shows that deviations from the expected ports not only validate the client analysis but may also reveal different clients using the same backhaul infrastructure.

\paragraph{\textbf{Counting Exits}}
We consider an NREN \texttt{/24} or \texttt{/64} prefix to host an exit of a provider on a given day if at least one sampled record exchanged with that provider's backhaul infrastructure remains after filtering incorrect ports and protocols.
We map each IPv4 and IPv6 prefix to its institutional customer using the NREN's internal address allocation records.
To protect the customers' privacy, the authors have received the address allocation records only in pseudonymized format.

Because customers may use NAT and dynamic address assignment, one prefix may cover many devices, and one device may appear in several prefixes over time.
After filtering, IPv4 carries \num{98.90}\% of sampled backhaul records (\num{9510413}) and \num{99.94}\% of estimated bytes (\num{11.72}\,TB); the remainder is IPv6.

\begin{figure*}[t]
    \centering
    \includegraphics[width=\textwidth]{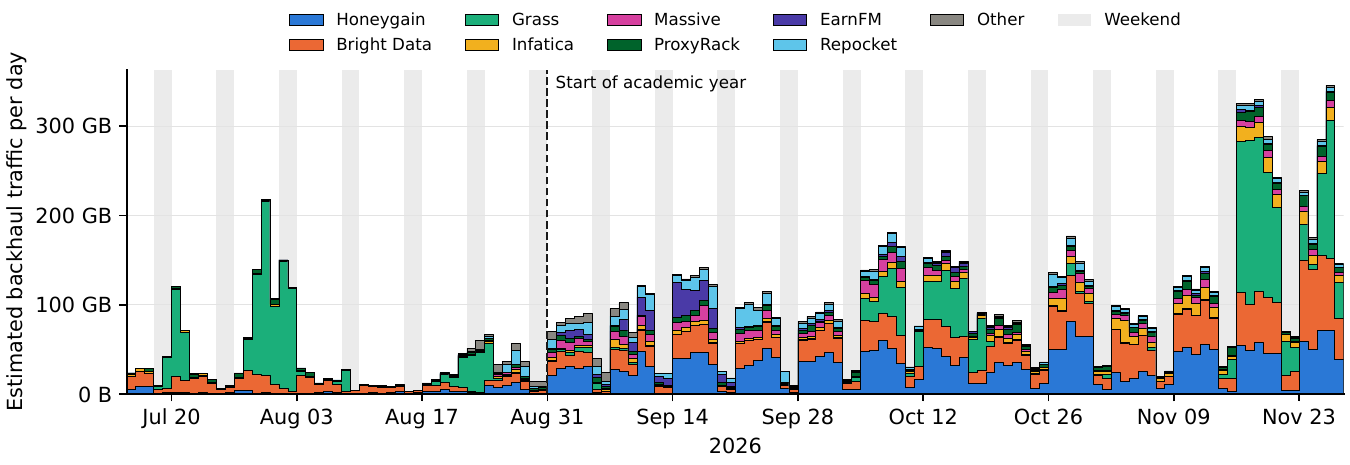}
    \caption{
        Backhaul bytes per day to known residential proxy backhaul infrastructure, by provider (packets sampled 1-in-1,000, totals estimated; 15 July to 27 November 2026).
        ``Other'' combines the remaining RESIP providers.
        Grey bands mark weekends; the dashed line marks the start of the academic year.
        Activity follows the weekly rhythm of campus presence and rises sharply once term begins.}
    \label{fig:measured_bytes_at_nren}
\end{figure*}

\subsection{Prevalence and Provider Share}
\label{sec:nren-prevalence}

\begin{figure}[t]
    \centering
    \includegraphics[width=\columnwidth]{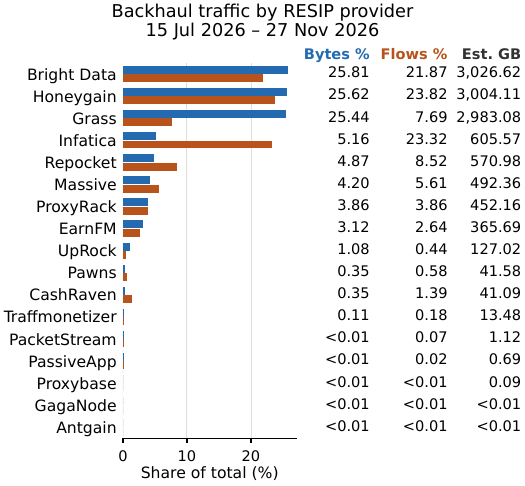}
    \caption{Relative share of traffic (bytes) within the NREN.}
    \label{fig:ioc_backhaul_provider_traffic_share}
\end{figure}

During the measurement window, \num{147} of the roughly \num{180} connected institutional customers hosted at least one exit (\cref{sec:nren-data}).
These institutions span the NREN's main sectors.
We observed connections to RESIP infrastructure at all \num{7} connected university medical centers, all \num{14} universities, and \num{33} of \num{34} universities of applied sciences.
Vocational schools form the largest group by count (\num{48} of \num{50} connected schools), while universities, which include student housing, account for the largest share of backhaul traffic volume (\num{51.2}\%).
Exits rarely come alone: the median affected institution hosts exits from \num{7} providers, \num{127} institutions (\num{86.4}\%) host more than one, and \num{42} host ten or more.

Three providers carry about a quarter of the estimated backhaul traffic each (\cref{fig:ioc_backhaul_provider_traffic_share}):
Bright Data (\num{25.8}\%), Honeygain (\num{25.6}\%), and Grass (\num{25.4}\%) together account for \num{76.8}\% of estimated backhaul traffic.
Also visible in \cref{fig:ioc_backhaul_provider_traffic_share} is the fact that while some providers only carry a small fraction of the total traffic attributed to RESIP exits, they do account for a large number of flows, suggesting many small flows.
For example, Infatica accounts for \num{23.3}\% of sampled flow records but only \num{5.2}\% of the traffic volume.
Infatica's Windows client keeps idle control connections to several backhaul servers open in parallel and keeps them alive with TCP keep-alive probes every \num{15}\,s and small application-level pings, which plausibly explains its many but small flow records.
Grass's clients, in contrast, carry all relayed requests of a device as streams over a single long-lived connection to the backhaul, which may concentrate the sampled packets of each relay burst (\cref{fig:measured_bytes_at_nren}) into only a few, large flow records.

Bright Data is observed at the highest number of institutions connected to the NREN (\num{134} of \num{147}). Interestingly, CashRaven, with only \num{0.35}\% of estimated backhaul traffic volume, appears at \num{85} institutions, more than Grass, which carries \num{25.4}\% of traffic and appears at \num{78} institutions.

The size of a provider's backhaul pool (\cref{tab:backhaul-country-provider}) only partly predicts its traffic at the NREN.
Honeygain and Bright Data lead both rankings, but CashRaven, with the third-largest pool (\num{515} addresses), accounts for only \num{0.35}\% of backhaul volume, while Massive accounts for \num{4.20}\% across just \num{12} addresses.

Pool size reflects a provider's global infrastructure, and the pool's location may indicate where most of its exits or customers are.
CashRaven's pool lies entirely in the United States (\num{347} addresses) and Singapore (\num{168}), and its parent company, Rayobyte, advises customers to run their scrapers in Singapore or near the US east coast~\cite{RayobyteEntryPoints2026}.
Both explanations fit CashRaven's small share of backhaul bytes at the NREN.

\subsection{Temporal Patterns}
\label{sec:nren-temporal}

\begin{figure}[t]
    \centering
    \includegraphics[width=\columnwidth]{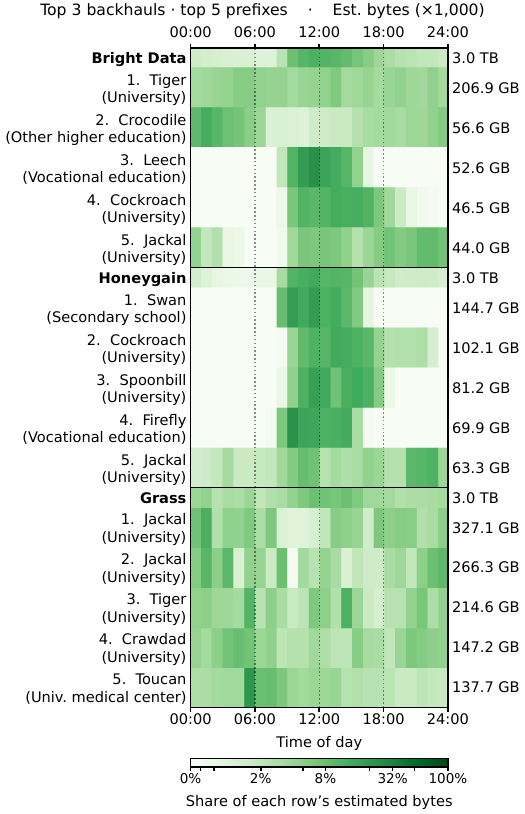}
    \caption{
        Backhaul traffic by hour of day for the three RESIP providers with the highest estimated traffic volume at the NREN.
        Bold rows summarize each provider across \textbf{all} observed prefixes.
        Numbered rows show the five highest-volume prefixes labeled by institution pseudonym and sector.
        Totals at the right are estimated from 1-in-1,000 sampling.}
    \label{fig:activity}
\end{figure}

Next, we turn our attention to the traffic patterns we can observe in flow data.
\cref{fig:measured_bytes_at_nren} shows the amount of traffic towards backhaul servers per provider per day from 15~July up to and including 27~November~2026.
We recall that the amount of relayed bytes is only an estimate based on the NREN's packet sampling rate of \num{1}-in-\num{1000}.

\paragraph{\textbf{Academic Calendar and Weekly Rhythm}}
Across the \num{32} complete weekdays observed before the start of term on 31~August, estimated backhaul traffic averaged \num{42.6}\,GB per weekday.
It rose to \num{82.4}\,GB per weekday in the first week of term and \num{150.9}\,GB during 12--16 October, about \num{3.5} times the pre-term level.
During 19--23 October, which coincided with the autumn break at some institutions, the weekday average fell to \num{76.4}\,GB.

From 31 August through 22 November, traffic fell every weekend.
Across the 12 weeks, estimated traffic averaged \num{37.3}\,GB per weekend day, or \num{28.9}\% of the weekday average of \num{129.1}\,GB.
This pattern is consistent with greater use of exits when people are on site and strongly suggests that exits are running on devices that users bring to campus or, possibly, desktop systems that they turn on at the start of the working day and off when users leave for home.

\paragraph{\textbf{Time of Day}}
\cref{fig:activity} provides a different view on this data, showing exit activity over the 24 hours of the day. The data shown in the figure aggregates observations over the entire period covered, from July to the end of November. The figure shows the top three providers in terms of traffic volume, and per provider the top five /24 IP prefixes in terms of traffic volume. Per prefix the figure shows the anonymized alias identifying the institution owning the prefix, with the type of institution below it in brackets. The top row for each provider shows the aggregate traffic use for all prefixes combined (and so reflects the provider's activity hours).

Looking at Bright Data and Honeygain, we see most activity take place between 08:00h and 18:00h local time, whereas for Grass traffic is spread out across the day.
If we look in more detail, we see that for Bright Data prefixes 3 and 4 and for Honeygain prefixes 1, 3 and 4 are almost exclusively limited to activity during working hours.
Additionally, for both of these providers we observe some cases where use is more spread out, suggesting activity in evening hours, and for 3 prefixes we observe traffic throughout the day, suggesting that devices hosting exits are switched on around the clock.
A possible explanation for this is student housing; we received confirmation from the NREN that some of the prefixes that show activity throughout the day are assigned to dormitories. 
Grass, in contrast, relays traffic almost uniformly across the day at all five of its top prefixes, including a university medical center, which suggests devices that stay on 24/7.

\subsection{Notification and Remediation}
\label{sec:notification}
Running RESIP software violates the NREN's Acceptable Use Policy (AUP). Because of this, the NREN's CERT notified the institutions at which it observed exits, in collaboration with the authors of this paper.
It notified \num{72} of its customer institutions in two rounds, in March and September 2026, and asked each to investigate the affected devices and remove the RESIP software where possible.
Each institution's notification consisted of multiple \emph{incidents} and each incident description contained flow data and timestamps for each detected RESIP provider.
The CERT received \num{47} responses and shared a short summary of each with the authors, without user identities (\cref{sec:ethics}).
We only report on responses which have been shared with the NREN's CERT; connected institutions may have also chosen to not explicitly report back.

\paragraph{\textbf{Attribution}}
In \num{33} responses, the institution identified at least one device or user, and in \num{8} more it placed the exit on a bring-your-own-device (BYOD) or guest network segment without further detail.
Only three institutions could not trace the exit: one because of NAT, one because the exit used public Wi-Fi, and one because its logs no longer covered the period.
The \num{24} responses that contain a count of the number of devices running exits report \num{64} in total, indicating that a single notification often covered multiple exits.

\paragraph{\textbf{Personal Devices}}
Of the \num{25} responses that state who owned the device, \num{21} mention personal devices of students, staff, or guests, among them a laptop in student housing, and four mention an institution-managed device.
One institution traced its exits to \num{13} students from several study programs. 
The presence of personal devices in the reports received from the institutions is consistent with the weekly and term-time rhythms we observed in \cref{sec:nren-temporal}.

\paragraph{\textbf{Origin of the Software}}
Eight responses say how the RESIP software came onto a device, and in five of these the user had not knowingly installed a RESIP client.
Three users had: a staff member installed Honeygain on a personal phone because it ``promises free money'', another user confirmed installing Honeygain's official app but did not say why, and a third said they had been experimenting with bandwidth-sharing applications.
Three responses found Infatica's standalone agent instead of its earning app, ByteBenefit; one of them found it on an institution-managed laptop.
Two institutions traced the agent to the K-Lite Codec Pack, a widely used bundle of media codecs~\cite{sophosPotentiallyUnwantedApplication}.
The agent carries the name of the Go module from which ByteBenefit's Windows client is built, and our list, derived from ByteBenefit (\cref{tab:client-corpus}), detected it.
The bundled agent and the user-installed client thus share their backhaul.

Another institution found Grass's browser extension
by searching its endpoint detection logs for a backhaul prefix from the notification.
The user said they did not know where the extension came from.
Because the extension was stored in the user's synchronized browser profile, it ran on every device on which the user had signed in, and a single installation yielded several exits.
Browsers left open on such devices may also help explain Grass's uniform daily activity shown in \cref{fig:activity}.
One further exit was identified on an Android TV box, a device class onto which proxy SDKs have been preloaded~\cite{ShuttingDoorXCPE}.

\paragraph{\textbf{Remediation}}
Institutions informed the user (four responses), removed the software or reinstalled the device (six), blocked or quarantined devices until they were cleaned (four), or suspended an account (one).

\paragraph{\textbf{Takeaway}}
Where an institution can map addresses to devices, a backhaul match leads to the device: \num{41} of \num{47} responses traced the exit to a device, user, or network segment, and only three could not.
Even for providers that claim to recruit exits with their own apps, exits also arrived through a codec pack and a synchronized browser profile, and only three of the eight responses that report on how the software was installed describe a user who knowingly chose to run a RESIP client.
A claimed user-installed distribution model therefore does not, by itself, imply that the installation took place with explicit informed consent from the user.

%% file: sections/resip_db_comparison.tex
\section{Comparison with Commercial Residential Proxy Databases}
\label{sec:db-comparison}

As was demonstrated in previous studies, RESIP providers are used for activities such as circumvention of content geo-blocking~\cite{khanStrangerVPNsInvestigating2023}, various forms of scraping~\cite{chiapponiBADPASSBotsTaking2022, chiapponiResidentialIPProxies2023, khanFirstLookUserInstalled2024} and other malicious purposes~\cite{miResidentEvilUnderstanding2019}. This has led commercial providers of IP-address reputation and information services to start collecting information on residential proxies that they make available to their customers as blocklists. 
Because RESIP providers sell access to their exit nodes, anyone with sufficient budget can enumerate part of a provider's exit pool by repeatedly requesting exits and recording the egress address~\cite{miResidentEvilUnderstanding2019, miYourPhoneMy2021, yangExtensiveStudyResidential2022, chiapponiBADPASSBotsTaking2022, huangShiningLightTunnel2024}; commercial IP-intelligence vendors build their residential-proxy databases in this way \cite{IPinfoResidentialProxyProblem}.

Such an enumeration captures a pool that changes constantly: mobile devices move between networks or go offline, and consumer ISPs reassign dynamic addresses.
Database entries therefore go stale quickly and can label addresses that no longer host a proxy client.
Backhaul observation avoids those problems, as the operator sees the enrolled device's connection to the provider regardless of whether a customer ever routed traffic through it; with sampled flow data, however, an exit that exchanges little traffic with its backhaul may leave no record.

We compare our backhaul-based detection with two commercially available residential-proxy databases, IPGeolocation.io (IPG) and IPinfo.io (IPI).
We additionally compare it with data from Nokia Deepfield (NDF). Unlike IPG and IPI, NDF does not sell its data as a standalone database; it combines several commercial feeds with Nokia's own observations.
Our NREN's network consists of multiple autonomous systems (ASes), but due to different database access agreements, we only consider the NREN's main AS\ifanonymous\else{} (AS1103)\fi.
All data sources (RESIP DBs) cover a one-week period from 9 to 15 November 2026.

\begin{table}[t]
	\centering
	\caption{IPv4 proxy listings and overlap with observed backhaul activity, 9--15 November 2026. IPG: IPGeolocation.io; IPI: IPinfo.io; NDF: Nokia Deepfield.}
	\label{tab:ipmetadata-general}
	\small
	\setlength{\aboverulesep}{0pt}
	\setlength{\belowrulesep}{0pt}
	\renewcommand{\arraystretch}{1.2}
	\rowcolors{2}{white}{black!4}
	\footnotesize
	\begin{tabular}{lrrr}
		\toprule
		\rowcolor{black!10}
		{\bf Metric} & {\bf IPG} & {\bf IPI} & {\bf NDF} \\
		\midrule
		Proxy sellers (total)                &  25 &  35 & 108 \\
		Proxy sellers (unique)               &   0 &   4 &  72 \\
		Listed IPv4 addresses (\texttt{/32}) & 229 & 389 & 2,764 \\
		Listed IPv4 prefixes (\texttt{/24})  & 185 & 281 & 1,253 \\
		\hspace*{0.5em}Coverage of observed \texttt{/24}s (\%)* & 14.7\% & 21.0\% & 64.4\% \\
		\midrule
		\rowcolor{white}\multicolumn{4}{l}{\textbf{Observations missed by our list}} \\
		\hspace*{0.5em}\texttt{/24}s listed by RESIP DB   &  16 &  40 & 514 \\
		\hspace*{0.5em}Relative difference (\%) & 8.6\% & 14.2\% & 41.0\% \\
		\bottomrule
		\addlinespace[3pt]
		\rowcolor{white}\multicolumn{4}{l}{\footnotesize *Based on 1,147 \texttt{/24} prefixes with observed backhaul traffic\vspace{-0.3em}} \\
		\rowcolor{white}\multicolumn{4}{l}{\footnotesize using our list (\cref{sec:backhaul_list}) on the NREN's main AS.} \\
	\end{tabular}
\end{table}

\paragraph{\textbf{General}}
During the week over which we run the comparison, IPG lists \num{229} individual IPv4 exit addresses, IPI has \num{389} addresses and NDF has \num{2764} (\cref{tab:ipmetadata-general}), which the RESIP DBs attribute to \num{25}, \num{35} and \num{108} proxy sellers, respectively.
Seller counts are not provider counts: one proxy network can be sold under several brands, as IPIDEA's was (\cref{sec:provider-selection}).
Of NDF's sellers, \num{72} appear in neither of the other two RESIP DBs.

\paragraph{\textbf{Backhaul Based}}

Our backhaul signals observe \num{169} of the \num{185} \texttt{/24}s listed by IPG (\num{91}\%), \num{241} of the \num{281} listed by IPI (\num{86}\%), and \num{739} of the \num{1253} listed by NDF (\num{59}\%).
Because these sources enumerate exits from the customer side, independently of our method, this overlap is an external check of our backhaul-based detection.
NDF's lower overlap is consistent with its wider scope: it attributes listings to 108 sellers, against 25 and 35 for the other two databases.

A key result, however, is how much the commercial databases miss. In the period over which we performed the comparison, we observed \num{1147} /24 prefixes with RESIP exit traffic in the main AS of the NREN. As shown in \cref{tab:ipmetadata-general}, the commercial providers do not fully cover this set: IPG's database only captures \num{14.7}\% of the prefixes, IPI captures \num{21.0}\%, and the most extensive commercial database, NDF, captures \num{64.4}\% of the prefixes. This suggests that the approach we take, where we map RESIP exits by monitoring for backhaul traffic, paints a much more complete picture of the presence of exits in the network of the NREN. Moreover, our approach has a much lower cost: it does not require constant enumeration of exits through subscriptions to RESIP providers. It also avoids the moral hazard of paying the very providers that facilitate problematic activities.

\paragraph{\textbf{Blind Spots}}

On the flip side, our approach also misses exits that are listed in the commercial databases we compare with. 
\cref{tab:ipmetadata-general} shows we miss \num{16} prefixes listed by IPG (\num{8.6}\%), \num{40} for IPI (\num{14.2}\%), and \num{514} for NDF (\num{41.0}\%).
Four explanations, which are not mutually exclusive, can account for the missing observations.

\emph{Incomplete enumeration.}
The exits may belong to a provider outside our corpus, or contact backhaul addresses of a covered provider that we did not discover.
The seller metadata attached to the IPG and IPI listings did not reveal a provider missing from our corpus.
In NDF's data, one prefix holds \num{17} addresses attributed to IPIDEA, a provider that is not in our corpus.

\emph{Exits that are not user-installed.}
Our corpus contains \emph{user-installed} clients only.
Exits recruited through malware or bundled SDKs of other providers, such as IPIDEA's, contact backhaul we never enumerate.
NDF combines several feeds and names \num{108} sellers, so it plausibly covers more such networks.

\emph{Sampling and address family.}
With \num{1}-in-\num{1000} packet sampling, an exit that relays little during the week leaves no sampled record (\cref{sec:nren-data}).
An exit that reaches its backhaul over IPv6 also appears in our data only under its IPv6 prefix, while the sources list IPv4 addresses.

\emph{Timing.}
The commercial databases and our backhaul list are updated on different schedules.
A listing in a commercial database may be stale because the address has since been reassigned. Similarly, a backhaul address that a provider newly assigns reaches the NREN's flow filter only with the next update of our list.

%% file: sections/ethics.tex
\section{Ethical Considerations}
\label{sec:ethics}

\paragraph{\textbf{Flow Data}}
The NREN processes flow data as part of its network security mandate under applicable law. 
We only have access to
records that match the backhaul list, and they are generalized to \texttt{/24} (IPv4) and \texttt{/64} (IPv6) prefixes before the authors see them.
The NREN's customer institutions are pseudonymized.
The NREN normally deletes flow records after \num{90} days; it granted an exception for the anonymized subset used in this paper.

\paragraph{\textbf{Notification}}
Deployment of residential proxies violates the acceptable use policy of the NREN. We collaborated with the NREN's CERT to notify affected institutions. Institutions independently decided if and how to follow up with their users.
The authors received only short summaries of responses, without user identities.

\paragraph{\textbf{Reverse Engineering and Lab Operation}}
We analyzed the RESIP clients only to determine how they communicate with their providers' infrastructure. We are subject to EU law, which
permits studying a program's functioning.
During dynamic analysis, the clients ran only as long as needed to observe their discovery and connection procedures; no third-party traffic passed through our lab.
When providers refused logins from our lab, we routed its traffic through eduVPN instances operated by academic institutions.
We did not use commercial residential proxies ourselves, as their exits may belong to users who never knowingly agreed to relay traffic.

\paragraph{\textbf{Active Measurements}}
We aim to minimise our impact on RESIP providers. In order to do so,
our collectors only request backhaul lists one to four times per day.
They resolve hostnames and send HTTP GET requests from Globalping probes, five per continent, and send POST requests through geographically distributed VPN nodes such as eduVPN.
Some collector scripts register a session with the provider to receive a backhaul list, but none connect to a backhaul server or accept customer traffic.
For Bright Data, we query the Censys search engine rather than scanning the Internet ourselves.

\paragraph{\textbf{Indicator Release}}
We make our list of backhaul addresses available upon request to academic researchers and network operators. As egressing traffic through RESIP exits violates the terms of service of many operators, and as there is ample evidence of misuse from previous studies on RESIP, we do not publicly disclose our list as it may lead RESIP providers to change their backhaul addresses.

%% file: sections/discussion.tex
\section{Discussion}
\label{sec:discussion}
Our findings demonstrate that communication with RESIP backhaul infrastructure provides a practical means of identifying RESIP participation in monitored networks.
However, the ability to detect and consequently investigate such activity raises questions beyond the technical aspects of our methodology.
In this section, we discuss the implications of our findings for network operators and researchers, as well as the limitations of our approach.

\subsection{Perspectives on RESIP Mitigation}
\label{sec:stakeholder_perspectives}
Over the course of our study, we were invited to present 
preliminary findings at several industry and security events and in dedicated briefings with individual organizations.
These engagements allowed us to discuss our findings with a broad range of stakeholders, including government agencies, law enforcement, commercial security companies, and consumer ISPs.
A common thread in these events and briefings is that RESIP exits are seen as highly concerning by stakeholders across the board.
A recurring theme in discussions was the difficulty of reliably identifying RESIP exits and addressing the associated abuse.
Some network operators, particularly smaller ISPs and research and education networks, indicated that they lacked dedicated threat intelligence on RESIPs altogether.

Consumer ISPs reported receiving abuse complaints from third parties concerning attacks originating from IP addresses assigned to their subscribers.
Some ISPs indicated that privacy constraints prevented them from proactively analyzing their subscribers' network connections for indications of RESIP participation, leaving them reliant on externally supplied indicators and abuse reports.
As a result, these operators have limited visibility into RESIP participation within their own networks and depend on observations made by external parties.

Beyond detection, several network operators expressed an interest in blocking access to RESIP backhaul infrastructure but raised concerns regarding net neutrality and the provisions in their acceptable use policies.
Unlike conventional botnet C2 infrastructure, RESIP backhaul infrastructure is not necessarily associated with compromised devices, complicating the justification for network-level blocking.
Concerns extended even to subscriber notifications, which operators feared could be perceived as intrusive monitoring or interference with how subscribers choose to use their Internet connections.
These discussions illustrate that addressing RESIP participation is not merely a technical challenge but also requires balancing network security, subscriber privacy, and user autonomy.
They also highlight a potential disconnect between the evolution of Internet abuse and the regulatory frameworks under which network operators are expected to address it.
RESIPs exemplify an emerging class of security challenges in which the distinction between legitimate use and malicious activity becomes increasingly blurred.

\subsection{On Ethically Sourced Vantage Points}
Commercial RESIP providers commonly advertise their proxy networks as ethically sourced, asserting that participating users consent to sharing their Internet connections with third parties.
However, of the eight notification responses at the NREN that say how RESIP software came onto a device, five describe a user who had not knowingly installed a RESIP client.
These observations raise ethical concerns regarding the use of commercial RESIP services in academic research.

Publicly accessible Internet measurement platforms, such as Globalping~\cite{RunningGlobalpingSoftware2025} and RIPE Atlas~\cite{UserdefinedMeasurementsRIPE}, impose restrictions on the types of measurements that participating nodes can perform.
For instance, Globalping limits the size of HTTP response bodies returned to researchers, while RIPE Atlas restricts HTTP measurements to designated targets under normal operation.
Beyond these restrictions, the availability of measurement vantage points depends on where participating nodes are deployed.
Consequently, researchers may be unable to find suitable nodes within specific autonomous systems or geographically isolated locations~\cite{TalkDetailsResidential2025}.

Commercial RESIP services offer researchers an alternative, providing greater flexibility in the types of supported network requests and access to geographical locations not covered by conventional measurement platforms.
Over the past decade, researchers have used infrastructure provided by RESIP companies, including through sponsored access to proxy resources (e.g., \cite{brusseeConceptualizingReverseGreat2026,jikeliDigitalRadicalizationCampus2026,zhangCharacterizingAnycastFlipping2025,mandaEfficacyConnectAmerica2024, paulDecodingDivideAnalyzing2023, chungTunnelingTransparencyLargeScale2016, Project4betaPartners, CarnegieMellonUniversity}).

These uses make the provenance of RESIP nodes relevant to the ethical assessment of academic measurements.
As the notification campaign at the NREN established, access granted by a RESIP provider does not, by itself, mean that the users whose devices forward the traffic knowingly agreed to this. 
For this reason, researchers relying on commercial RESIP services should critically examine providers' claims of informed participation~\cite{ShuttingDoorXCPE} and explicitly acknowledge any remaining uncertainty in their ethics assessments.

\subsection{Limitations}
Our study has several limitations concerning the investigation of detected RESIP nodes and the completeness of our IP-based detection methodology.

Investigating every detected RESIP node at institutions connected to the NREN was not feasible due to both technical and non-technical constraints.
Some institutions provide unauthenticated guest network access, making retrospective attribution of RESIP activity to individual devices or users difficult or impossible.
Furthermore, investigations depend on the willingness of device owners to cooperate.
Of the notification responses that state who owned the device, \num{21} of \num{25} mention personal (BYOD) devices (\cref{sec:notification}), over which institutions generally have little administrative control.
Consequently, our observations regarding user awareness and informed consent are limited to the cases that could be investigated and likely constitute the proverbial tip of the iceberg.

Our detection methodology relies on IP addresses that can be attributed to RESIP infrastructure with sufficient confidence.
However, providers can place endpoints behind shared infrastructure such as Cloudflare, where one IP address serves many unrelated services, so communication with such an address alone does not establish RESIP participation.
In our data, only backend API hosts sit behind such infrastructure, and we exclude them from our indicators (\cref{sec:backhaul_list}); a provider that moved its backhaul there would evade IP-based detection.
This trade-off prioritizes detection precision over coverage, potentially leaving RESIP activity conducted through shared infrastructure unobserved. 

Moreover, our corpus covers only providers that distribute \emph{user-installed} clients.
Proxy networks 
that recruit exits through malware connect to backhaul servers we did not enumerate (\cref{sec:db-comparison}).
The results of our analysis at the NREN, and any results obtained with our list on other networks, therefore constitute a conservative lower bound on RESIP exit activity.

%% file: sections/conclusion.tex
\section{Conclusion}

RESIP providers are a growing concern for operators and service providers. Governments and industry bodies worldwide warn against the risks of RESIP providers, as there is more and more evidence that residential proxies play a role in abuse \cite{certplpolskaProxyRezydencyjneDzialanie, iBarryResidentialProxies, ncscResidentialProxiesHun, comcastlabsctrlResProxiesWhatHasnt2025, japanMinPolResip}.
This threatens online services and at the same time poses a risk for network operators whose networks contain exits, as it damages the reputation of their address space.

In this paper we set out to study a hitherto under-explored aspect of RESIPs: the backhaul infrastructure that providers use to relay traffic from their customers to exit proxies. By analyzing the communication protocols of \num{19} RESIP clients from \num{17} RESIP providers, we identified and characterized their backhaul infrastructure, discovering \num{3900} unique, non-shared IP addresses across \num{24} hosting operators.

Using the backhaul IPs we collected, we uncovered the presence of RESIP exits in networks at scale, using flow monitoring tools commonly deployed by network operators. During a 4.5-month monitoring campaign at a major National Research and Education Network (NREN), we unveiled the extent to which RESIP exits are present in large networks. Furthermore, we showed that exit proxy activity often follows human activity, both intra-day and in accordance with academic term activity. Together with the NREN, we performed a large-scale notification campaign to make the NREN's customers aware of exit proxies in their network. During this campaign we learned that users are often unaware that they are running an exit. We also compared our results at the NREN to the visibility into proxy exits available from commercial IP reputation providers. This showed that while our approach has limitations, we uncover significantly more exits than commercial providers have in their datasets, demonstrating the viability of our approach.

Taken together, our results have two key takeaways. First, RESIP providers often operate complex backhaul infrastructure. Monitoring traffic to this infrastructure provides a scalable avenue for identifying exit proxies in large networks, and uncovers significantly more exits than existing commercial approaches. Second, the notification campaign conducted together with the NREN demonstrated that users are often unaware they are running an exit proxy. While previous work showed unwilling participation through hacked devices~\cite{miResidentEvilUnderstanding2019}, to the best of our knowledge this is the first conclusive evidence that this is also the case for ``user-installed'' proxies. This raises serious concerns about claims from RESIP providers that they ethically source proxies and has implications for the use of RESIP providers for academic studies.

%% file: sections/ai_disclosure.tex
\section*{Acknowledgements}
We would like to thank the NREN for filtering the flow data based on our methodology and supplying us with the resulting data, as well as responses from the end-user notification campaign.
We would also like to thank, in alphabetical order, \textbf{IPGeolocation.io}, \textbf{IPinfo.io} as well as \textbf{Nokia} for supplying us with a copy of their residential proxy database.

\paragraph{\bf AI Disclosure}
Generative AI tools were used to support language editing and the development and debugging of analysis code.
ChatGPT (OpenAI) assisted with these tasks.
Additionally, Claude Opus (Anthropic) and OpenAI models accessed through the Daybreak Blue program were used to revisit and validate findings from our initial, manual reverse engineering of RESIP clients.

Generative AI was not used to generate measurement data, conduct network measurements, or determine the scientific conclusions of this study.
All AI-assisted outputs were reviewed and verified by the authors, who retain full responsibility for the manuscript and its conclusions.

%% file: sections/appendices.tex
\appendices
\input{tables/provider_as_table_appendix.tex}

\begin{figure*}[p]
    \section{All Provider Sightings}
    \label{app:all-provider-sightings}
    
    \centering
    \includegraphics[
    width=\textwidth,
    height=0.85\textheight,
    keepaspectratio
    ]{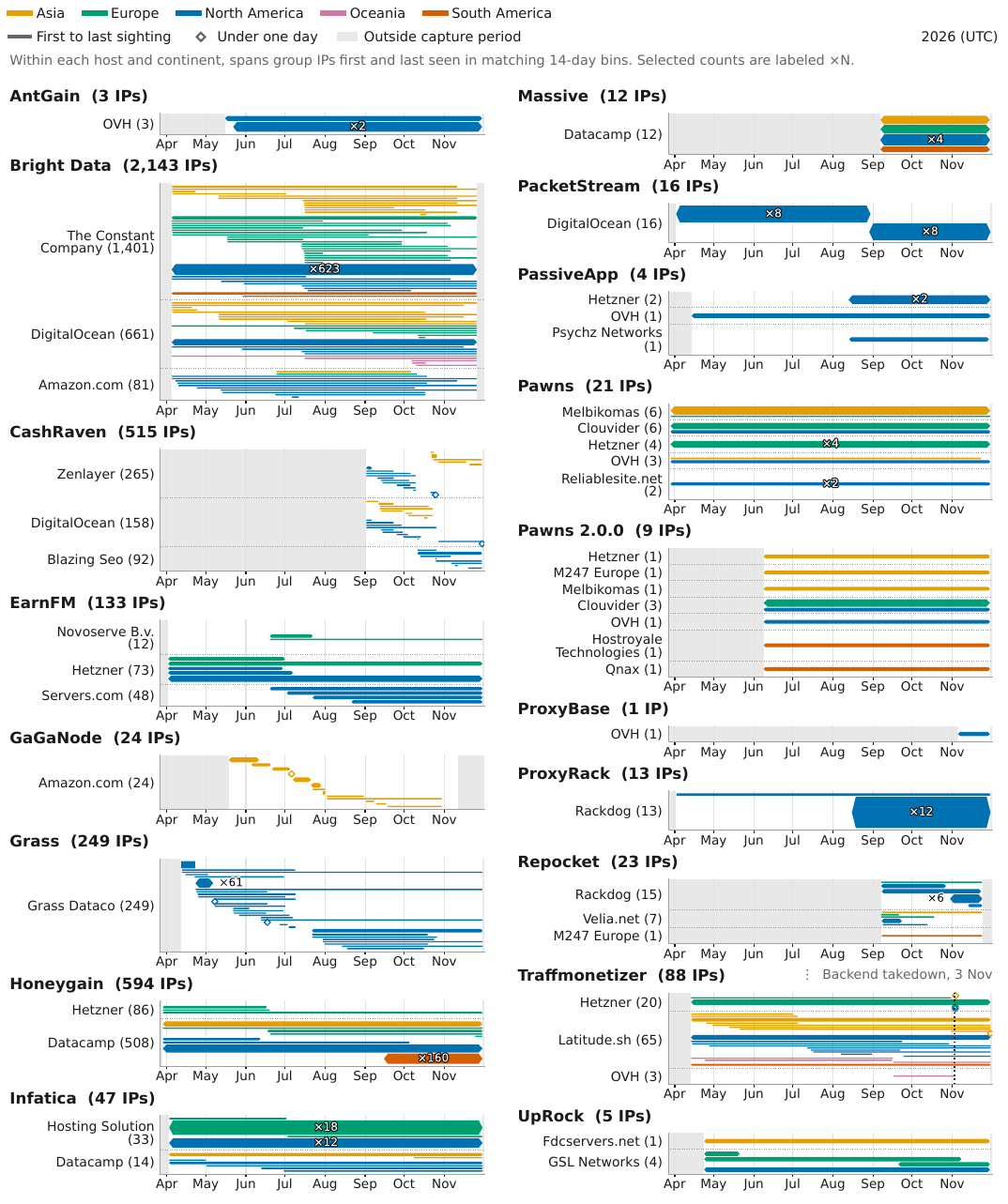}
    \caption{First and last sightings of backhaul IPs across all 17 RESIP
        providers. The two Pawns capture series are shown separately.
        Shading marks dates outside each series' capture period.}
    \label{fig:all-provider-sightings}
\end{figure*}

%% file: tables/provider_as_table_appendix.tex
\twocolumn[{%
\section{Backhaul IPs by Autonomous System}
\label{app:backhaul-as}
\begingroup
\expandafter\def\csname @captype\endcsname{table}
\centering
\caption{Distinct Backhaul IPs by AS Operator, Autonomous System, and RESIP Provider}
\label{tab:backhaul-as-provider-appendix}
\footnotesize
\setlength{\aboverulesep}{0pt}
\setlength{\belowrulesep}{0pt}
\renewcommand{\arraystretch}{1.2}
\def\providerasrows{
\toprule
\rowcolor{black!10}
AS operator & ASN & \rotatebox{90}{Bright Data\hspace{3pt}} & \rotatebox{90}{Honeygain\hspace{3pt}} & \rotatebox{90}{CashRaven\hspace{3pt}} & \rotatebox{90}{Grass\hspace{3pt}} & \rotatebox{90}{EarnFM\hspace{3pt}} & \rotatebox{90}{Traffmonetizer\hspace{3pt}} & \rotatebox{90}{Infatica\hspace{3pt}} & \rotatebox{90}{Pawns\hspace{3pt}} & \rotatebox{90}{GaGaNode\hspace{3pt}} & \rotatebox{90}{Repocket\hspace{3pt}} & \rotatebox{90}{PacketStream\hspace{3pt}} & \rotatebox{90}{ProxyRack\hspace{3pt}} & \rotatebox{90}{Massive\hspace{3pt}} & \rotatebox{90}{UpRock\hspace{3pt}} & \rotatebox{90}{PassiveApp\hspace{3pt}} & \rotatebox{90}{AntGain\hspace{3pt}} & \rotatebox{90}{ProxyBase\hspace{3pt}} & \rotatebox{90}{Total\hspace{3pt}} &  & \% \\
\midrule
The Constant Company & 20473 & 1,401 &  &  &  &  &  &  &  &  &  &  &  &  &  &  &  &  & 1,401 &  & 35.92 \\
\rowcolor{black!4}DigitalOcean & 14061 & 661 &  & 158 &  &  &  &  &  &  &  & 16 &  &  &  &  &  &  & 835 &  & 21.41 \\
Datacamp & 212238 &  & 493 &  &  &  &  &  &  &  &  &  &  & 6 &  &  &  &  & 499 &  &  \\
 & 60068 &  & 15 &  &  &  &  & 14 &  &  &  &  &  & 6 &  &  &  &  & 35 & \rdelim\rbrace{-1.5}[0.3em]{*} & \multirow{-2}{*}{13.69} \\
\rowcolor{black!4}Zenlayer & 62610 &  &  & 265 &  &  &  &  &  &  &  &  &  &  &  &  &  &  & 265 &  & 6.79 \\
Grass DataCo & 23511 &  &  &  & 249 &  &  &  &  &  &  &  &  &  &  &  &  &  & 249 &  & 6.38 \\
\rowcolor{black!4}Hetzner & 24940 &  & 86 &  &  & 27 & 17 &  & 4 &  &  &  &  &  &  &  &  &  & 134 &  &  \\
\rowcolor{black!4} & 213230 &  &  &  &  & 46 & 1 &  &  &  &  &  &  &  &  & 2 &  &  & 49 &  &  \\
\rowcolor{black!4} & 215859 &  &  &  &  &  & 1 &  & 1 &  &  &  &  &  &  &  &  &  & 2 &  &  \\
\rowcolor{black!4} & 212317 &  &  &  &  &  & 1 &  &  &  &  &  &  &  &  &  &  &  & 1 & \rdelim\rbrace{-3.5}[0.3em]{*} & \multirow{-4}{*}{4.77} \\
Amazon & 14618 & 73 &  &  &  &  &  &  &  &  &  &  &  &  &  &  &  &  & 73 &  &  \\
 & 16509 & 8 &  &  &  &  &  &  &  & 24 &  &  &  &  &  &  &  &  & 32 & \rdelim\rbrace{-1.5}[0.3em]{*} & \multirow{-2}{*}{2.69} \\
\rowcolor{black!4}Blazing SEO & 397630 &  &  & 92 &  &  &  &  &  &  &  &  &  &  &  &  &  &  & 92 &  & 2.36 \\
Latitude.sh & 396356 &  &  &  &  &  & 65 &  &  &  &  &  &  &  &  &  &  &  & 65 &  & 1.67 \\
\rowcolor{black!4}Servers.com & 7979 &  &  &  &  & 48 &  &  &  &  &  &  &  &  &  &  &  &  & 48 &  & 1.23 \\
Hosting Solution & 14576 &  &  &  &  &  &  & 33 &  &  &  &  &  &  &  &  &  &  & 33 &  & 0.85 \\
\rowcolor{black!4}Rackdog & 398465 &  &  &  &  &  &  &  &  &  & 15 &  & 13 &  &  &  &  &  & 28 &  & 0.72 \\
NovoServe & 198969 &  &  &  &  & 12 &  &  &  &  &  &  &  &  &  &  &  &  & 12 &  & 0.31 \\
\rowcolor{black!4}OVH & 16276 &  &  &  &  &  & 3 &  & 4 &  &  &  &  &  &  & 1 & 3 & 1 & 12 &  & 0.31 \\
Clouvider & 62240 &  &  &  &  &  &  &  & 9 &  &  &  &  &  &  &  &  &  & 9 &  & 0.23 \\
\rowcolor{black!4}Melbikomas & 8849 &  &  &  &  &  &  &  & 6 &  &  &  &  &  &  &  &  &  & 6 &  &  \\
\rowcolor{black!4} & 56630 &  &  &  &  &  &  &  & 1 &  &  &  &  &  &  &  &  &  & 1 & \rdelim\rbrace{-1.5}[0.3em]{*} & \multirow{-2}{*}{0.18} \\
Velia.net & 30083 &  &  &  &  &  &  &  &  &  & 4 &  &  &  &  &  &  &  & 4 &  &  \\
 & 29066 &  &  &  &  &  &  &  &  &  & 3 &  &  &  &  &  &  &  & 3 & \rdelim\rbrace{-1.5}[0.3em]{*} & \multirow{-2}{*}{0.18} \\
\rowcolor{black!4}GSL Networks & 137409 &  &  &  &  &  &  &  &  &  &  &  &  &  & 4 &  &  &  & 4 &  & 0.10 \\
M247 & 9009 &  &  &  &  &  &  &  & 1 &  & 1 &  &  &  &  &  &  &  & 2 &  & 0.05 \\
\rowcolor{black!4}ReliableSite & 23470 &  &  &  &  &  &  &  & 2 &  &  &  &  &  &  &  &  &  & 2 &  & 0.05 \\
FDCservers & 30058 &  &  &  &  &  &  &  &  &  &  &  &  &  & 1 &  &  &  & 1 &  & 0.03 \\
\rowcolor{black!4}HostRoyale & 203020 &  &  &  &  &  &  &  & 1 &  &  &  &  &  &  &  &  &  & 1 &  & 0.03 \\
Psychz Networks & 40676 &  &  &  &  &  &  &  &  &  &  &  &  &  &  & 1 &  &  & 1 &  & 0.03 \\
\rowcolor{black!4}Qnax & 268581 &  &  &  &  &  &  &  & 1 &  &  &  &  &  &  &  &  &  & 1 &  & 0.03 \\
\midrule
\textbf{Total} &  & 2,143 & 594 & 515 & 249 & 133 & 88 & 47 & 30 & 24 & 23 & 16 & 13 & 12 & 5 & 4 & 3 & 1 & \textbf{3,900} &  & \textbf{100.00} \\
\bottomrule
}
\setlength{\tabcolsep}{0pt}
\sbox0{\begin{tabular}{lrrrrrrrrrrrrrrrrrrrrr}\providerasrows\end{tabular}}
\setlength{\tabcolsep}{\dimexpr(\textwidth-\wd0)/44\relax}
\ifdim\tabcolsep>6pt\relax\setlength{\tabcolsep}{6pt}\fi
\ifdim\tabcolsep<0pt\relax\setlength{\tabcolsep}{0pt}\fi
\begin{tabular}{lrrrrrrrrrrrrrrrrrrrrr}\providerasrows\end{tabular}
\par\vspace{3pt}
\parbox{\the\dimexpr\wd0+44\tabcolsep\relax}{%
\footnotesize\raggedright
17 RESIP providers; 31 autonomous systems, 24 known operators. Rows are ordered by operator total. Percentages show each operator's share of all provider/IP pairs. Empty cells mean no IPs. Pawns captures are merged.}
\endgroup
\vspace{\baselineskip}
}]

%% file: main.bbl
\begin{thebibliography}{10}
\providecommand{\url}[1]{#1}
\csname url@samestyle\endcsname
\providecommand{\newblock}{\relax}
\providecommand{\bibinfo}[2]{#2}
\providecommand{\BIBentrySTDinterwordspacing}{\spaceskip=0pt\relax}
\providecommand{\BIBentryALTinterwordstretchfactor}{4}
\providecommand{\BIBentryALTinterwordspacing}{\spaceskip=\fontdimen2\font plus
\BIBentryALTinterwordstretchfactor\fontdimen3\font minus
  \fontdimen4\font\relax}
\providecommand{\BIBforeignlanguage}[2]{{%
\expandafter\ifx\csname l@#1\endcsname\relax
\typeout{** WARNING: IEEEtran.bst: No hyphenation pattern has been}%
\typeout{** loaded for the language `#1'. Using the pattern for}%
\typeout{** the default language instead.}%
\else
\language=\csname l@#1\endcsname
\fi
#2}}
\providecommand{\BIBdecl}{\relax}
\BIBdecl

\bibitem{miResidentEvilUnderstanding2019}
\BIBentryALTinterwordspacing
X.~Mi, X.~Feng, X.~Liao, B.~Liu, X.~Wang, F.~Qian, Z.~Li, S.~Alrwais, L.~Sun,
  and Y.~Liu, ``Resident {{Evil}}: {{Understanding Residential IP Proxy}} as a
  {{Dark Service}},'' in \emph{2019 {{IEEE Symposium}} on {{Security}} and
  {{Privacy}} ({{SP}})}.\hskip 1em plus 0.5em minus 0.4em\relax IEEE, pp.
  1185--1201. [Online]. Available:
  \url{https://ieeexplore.ieee.org/document/8835239/}
\BIBentrySTDinterwordspacing

\bibitem{yangExtensiveStudyResidential2022}
\BIBentryALTinterwordspacing
M.~Yang, Y.~Yu, X.~Mi, S.~Tang, S.~Guo, Y.~Li, X.~Zheng, and H.~Duan, ``An
  {{Extensive Study}} of {{Residential Proxies}} in {{China}},'' in
  \emph{Proceedings of the 2022 {{ACM SIGSAC Conference}} on {{Computer}} and
  {{Communications Security}}}.\hskip 1em plus 0.5em minus 0.4em\relax ACM, pp.
  3049--3062. [Online]. Available:
  \url{https://dl.acm.org/doi/10.1145/3548606.3559377}
\BIBentrySTDinterwordspacing

\bibitem{chiapponiResidentialIPProxies2023}
\BIBentryALTinterwordspacing
E.~Chiapponi, M.~Dacier, and O.~Thonnard, ``Inside {{Residential IP Proxies}}:
  {{Lessons Learned}} from {{Large Measurement Campaigns}},'' in \emph{2023
  {{IEEE European Symposium}} on {{Security}} and {{Privacy Workshops}}
  ({{EuroS}}\&{{PW}})}.\hskip 1em plus 0.5em minus 0.4em\relax IEEE, pp.
  501--512. [Online]. Available:
  \url{https://ieeexplore.ieee.org/document/10190651/}
\BIBentrySTDinterwordspacing

\bibitem{ResidentialproxyBotnetsDDoS}
\BIBentryALTinterwordspacing
C.~Labovitz. One year later: The residential proxy botnet problem got bigger,
  not smaller. Nokia Blog. [Online]. Available:
  \url{https://www.nokia.com/blog/one-year-later-the-residential-proxy-botnet-problem-got-bigger-not-smaller/}
\BIBentrySTDinterwordspacing

\bibitem{WantRentInternet2026}
\BIBentryALTinterwordspacing
B.~Krebs. Want to {{Rent}} an {{Internet Address}} at the {{White House}}? –
  {{Krebs}} on {{Security}}. KrebsOnSecurity. [Online]. Available:
  \url{https://krebsonsecurity.com/2026/11/want-to-rent-an-internet-address-at-the-white-house/}
\BIBentrySTDinterwordspacing

\bibitem{EvadingResidentialProxy}
\BIBentryALTinterwordspacing
{Federal Bureau of Investigation (FBI)}. Evading {{Residential Proxy
  Networks}}: {{Protecting Your Devices}} from {{Becoming}} a {{Tool}} for
  {{Criminals}}. Federal Bureau of Investigation. [Online]. Available:
  \url{https://www.fbi.gov/investigate/cyber/alerts/2026/evading-residential-proxy-networks-protecting-your-devices-from-becoming-a-tool-for-criminals}
\BIBentrySTDinterwordspacing

\bibitem{khanFirstLookUserInstalled2024}
\BIBentryALTinterwordspacing
E.~Khan, E.~Chiapponi, M.~Verkleij, A.~Sperotto, R.~Van Rijswijk-Deij, and
  J.~Van Der Ham-De~Vos, ``A {{First Look}} at {{User-Installed Residential
  Proxies From}} a {{Network Operator}}’s {{Perspective}},'' in \emph{2024
  20th {{International Conference}} on {{Network}} and {{Service Management}}
  ({{CNSM}})}.\hskip 1em plus 0.5em minus 0.4em\relax IEEE, pp. 1--9. [Online].
  Available: \url{https://ieeexplore.ieee.org/document/10814519/}
\BIBentrySTDinterwordspacing

\bibitem{huangShiningLightTunnel2024}
\BIBentryALTinterwordspacing
R.~Huang, D.~Zhao, X.~Mi, and X.~Wang. Shining {{Light}} into the {{Tunnel}}:
  {{Understanding}} and {{Classifying Network Traffic}} of {{Residential
  Proxies}}. [Online]. Available: \url{http://arxiv.org/abs/2404.10610}
\BIBentrySTDinterwordspacing

\bibitem{miYourPhoneMy2021}
\BIBentryALTinterwordspacing
X.~Mi, S.~Tang, Z.~Li, X.~Liao, F.~Qian, and X.~Wang, ``Your {{Phone}} is {{My
  Proxy}}: {{Detecting}} and {{Understanding Mobile Proxy Networks}},'' in
  \emph{Proceedings 2021 {{Network}} and {{Distributed System Security
  Symposium}}}.\hskip 1em plus 0.5em minus 0.4em\relax Internet Society.
  [Online]. Available:
  \url{https://www.ndss-symposium.org/wp-content/uploads/ndss2021_3B-2_24008_paper.pdf}
\BIBentrySTDinterwordspacing

\bibitem{LGBanResidential2026}
\BIBentryALTinterwordspacing
B.~Krebs. {{LG}} to {{Ban Residential Proxies}} from {{Smart TV Apps}} –
  {{Krebs}} on {{Security}}. KrebsOnSecurity. [Online]. Available:
  \url{https://krebsonsecurity.com/2026/07/lg-to-ban-residential-proxies-from-smart-tv-apps/}
\BIBentrySTDinterwordspacing

\bibitem{SatoriThreatIntelligence}
\BIBentryALTinterwordspacing
{Satori Threat Intelligence and Research Team}. Satori {{Threat Intelligence
  Disruption}}: {{BADBOX}} 2.0 {{Targets Consumer Devices}} with {{Multiple
  Fraud Schemes}} - {{HUMAN Security}}. HUMAN Blog. [Online]. Available:
  \url{https://www.humansecurity.com/learn/blog/satori-threat-intelligence-disruption-badbox-2-0/}
\BIBentrySTDinterwordspacing

\bibitem{AisuruBotnetShifts2025}
\BIBentryALTinterwordspacing
B.~Krebs. Aisuru {{Botnet Shifts}} from {{DDoS}} to {{Residential Proxies}} –
  {{Krebs}} on {{Security}}. KrebsOnSecurity. [Online]. Available:
  \url{https://krebsonsecurity.com/2025/10/aisuru-botnet-shifts-from-ddos-to-residential-proxies/}
\BIBentrySTDinterwordspacing

\bibitem{jangDissectingMellowtelBandwidthasaService2026}
\BIBentryALTinterwordspacing
H.~D. Jang, A.~Pandey, M.~Varvello, F.~E. Bustamante, and Y.~Zaki, ``Dissecting
  {{Mellowtel}}: {{Bandwidth}}-as-a-{{Service Through Browser
  Extensions}}.''\hskip 1em plus 0.5em minus 0.4em\relax ACM, pp. 416--432.
  [Online]. Available: \url{https://dl.acm.org/doi/10.1145/3777912.3839816}
\BIBentrySTDinterwordspacing

\bibitem{april2InvisibleArmyResidential}
\BIBentryALTinterwordspacing
{GreyNoise}. The {{Invisible Army}}: {{Residential Proxy Abuse}} in
  {{Internet-Scale Attack Traffic}}. GreyNoise Blog. [Online]. Available:
  \url{https://www.greynoise.io/resources/invisible-army-residential-proxy-abuse-report}
\BIBentrySTDinterwordspacing

\bibitem{atcpLarva250122026Proxyware2026}
\BIBentryALTinterwordspacing
{ATCP}. Larva-25012: {{A}} 2026 {{Proxyware Distribution Campaign}} by the
  {{Threat Actor}} ({{DigitalPulse}}, {{SOAX}}, {{Appsalt}}, {{IPRoyal}}).
  ASEC. [Online]. Available: \url{https://asec.ahnlab.com/en/95516/}
\BIBentrySTDinterwordspacing

\bibitem{DisruptingWorldsLargest}
\BIBentryALTinterwordspacing
{Google Threat Intelligence}. Disrupting the {{World}}'s {{Largest Residential
  Proxy Network}}. Google Cloud Blog. [Online]. Available:
  \url{https://cloud.google.com/blog/topics/threat-intelligence/disrupting-largest-residential-proxy-network}
\BIBentrySTDinterwordspacing

\bibitem{ShuttingDoorXCPE}
\BIBentryALTinterwordspacing
------. Shutting the {{Door}} on the {{XCPE Botnet}}. Google Cloud Blog.
  [Online]. Available:
  \url{https://cloud.google.com/blog/topics/threat-intelligence/shutting-the-door-on-the-xcpe-botnet}
\BIBentrySTDinterwordspacing

\bibitem{IPinfoResidentialProxyProblem}
\BIBentryALTinterwordspacing
T.~Martins and F.~Donnini. The {{Residential Proxy Problem}}: {{Shared
  Infrastructure}} and {{Rapid Rotation}}. [Online]. Available:
  \url{https://ipinfo.io/blog/residential-proxy-shared-infrastructure-churn}
\BIBentrySTDinterwordspacing

\bibitem{chiapponiBADPASSBotsTaking2022}
\BIBentryALTinterwordspacing
E.~Chiapponi, M.~Dacier, O.~Thonnard, M.~Fangar, and V.~Rigal, ``{{BADPASS}}:
  {{Bots Taking ADvantage}} of {{Proxy}} as a {{Service}},'' in
  \emph{Information {{Security Practice}} and {{Experience}}}, C.~Su,
  D.~Gritzalis, and V.~Piuri, Eds.\hskip 1em plus 0.5em minus 0.4em\relax
  Springer International Publishing, vol. 13620, pp. 327--344. [Online].
  Available: \url{https://link.springer.com/10.1007/978-3-031-21280-2_18}
\BIBentrySTDinterwordspacing

\bibitem{aliRTTAdversariallyRobust2026}
\BIBentryALTinterwordspacing
T.~Ali, S.~Yoosuf, M.~Rabhi, M.~Al-Sabah, and H.~Yun, ``Beyond {{RTT}}: {{An
  Adversarially Robust Two-Tiered Approach For Residential Proxy Detection}},''
  in \emph{Proceedings 2026 {{Network}} and {{Distributed System Security
  Symposium}}}.\hskip 1em plus 0.5em minus 0.4em\relax Internet Society.
  [Online]. Available:
  \url{https://www.ndss-symposium.org/wp-content/uploads/2026-f2086-paper.pdf}
\BIBentrySTDinterwordspacing

\bibitem{ParticipantsEduVPN2019}
\BIBentryALTinterwordspacing
{eduVPN}. Participating {{Countries}} and {{Institutions}}. [Online].
  Available: \url{https://www.eduvpn.org/countries/}
\BIBentrySTDinterwordspacing

\bibitem{durumericSearchEngineBacked2015}
\BIBentryALTinterwordspacing
Z.~Durumeric, D.~Adrian, A.~Mirian, M.~Bailey, and J.~A. Halderman, ``A
  {{Search Engine Backed}} by {{Internet-Wide Scanning}},'' in
  \emph{Proceedings of the 22nd {{ACM SIGSAC Conference}} on {{Computer}} and
  {{Communications Security}}}, ser. {{CCS}} '15.\hskip 1em plus 0.5em minus
  0.4em\relax Association for Computing Machinery, pp. 542--553. [Online].
  Available: \url{https://dl.acm.org/doi/10.1145/2810103.2813703}
\BIBentrySTDinterwordspacing

\bibitem{RayobyteEntryPoints2026}
\BIBentryALTinterwordspacing
{Rayobyte}. Entry points. Rayobyte Documentation. [Online]. Available:
  \url{https://docs.rayobyte.com/proxies/connecting/entry-points/}
\BIBentrySTDinterwordspacing

\bibitem{RayobyteFormerlyBlazing}
\BIBentryALTinterwordspacing
------. About {{Rayobyte}}, {{Formerly Blazing SEO}}. Rayobyte About. [Online].
  Available: \url{https://rayobyte.com/about/}
\BIBentrySTDinterwordspacing

\bibitem{sophosPotentiallyUnwantedApplication}
\BIBentryALTinterwordspacing
{Sophos}. Potentially {{Unwanted Application}} detection release for {{Infatica
  P2B}} in {{Non-Standard Location}}. [Online]. Available:
  \url{https://support.sophos.com/support/s/article/KBA-000043735?language=en_US}
\BIBentrySTDinterwordspacing

\bibitem{khanStrangerVPNsInvestigating2023}
\BIBentryALTinterwordspacing
E.~Khan, A.~Sperotto, J.~Van Der~Ham, and R.~Van Rijswijk-Deij, ``Stranger
  {{VPNs}}: {{Investigating}} the {{Geo-Unblocking Capabilities}} of
  {{Commercial VPN Providers}},'' in \emph{Passive and {{Active Measurement}}},
  A.~Brunstrom, M.~Flores, and M.~Fiore, Eds.\hskip 1em plus 0.5em minus
  0.4em\relax Springer Nature Switzerland, vol. 13882, pp. 46--68. [Online].
  Available: \url{https://link.springer.com/10.1007/978-3-031-28486-1_3}
\BIBentrySTDinterwordspacing

\bibitem{RunningGlobalpingSoftware2025}
\BIBentryALTinterwordspacing
S.~Mischinger. Is running a {{Globalping}} software probe secure? Globalping
  Blog. [Online]. Available:
  \url{https://blog.globalping.io/how-secure-is-running-globalping-probes/}
\BIBentrySTDinterwordspacing

\bibitem{UserdefinedMeasurementsRIPE}
\BIBentryALTinterwordspacing
{RIPE NCC}. User-defined {{Measurements}}. RIPE Atlas Documentation. [Online].
  Available:
  \url{https://atlas.ripe.net/docs/getting-started/user-defined-measurements}
\BIBentrySTDinterwordspacing

\bibitem{TalkDetailsResidential2025}
\BIBentryALTinterwordspacing
C.~Visser. Residential {{Proxies}}: {{A Double-Edged Sword}} for {{Network
  Research}}. RIPE91. [Online]. Available:
  \url{https://ripe91.ripe.net/programme/meeting-plan/sessions/10/MPWF8D/}
\BIBentrySTDinterwordspacing

\bibitem{brusseeConceptualizingReverseGreat2026}
\BIBentryALTinterwordspacing
V.~Brussee, ``Conceptualizing the reverse great firewall: Cybersecurity and the
  logics of government geo-blocking in {{China}},'' vol.~12, no.~1, p. tyag005.
  [Online]. Available:
  \url{https://academic.oup.com/cybersecurity/article/doi/10.1093/cybsec/tyag005/8465357}
\BIBentrySTDinterwordspacing

\bibitem{jikeliDigitalRadicalizationCampus2026}
\BIBentryALTinterwordspacing
G.~Jikeli and D.~Miehling, ``Digital {{Radicalization}} and {{Campus
  Antisemitism}}: {{The Role}} of {{Social Media Networks}} in {{Mainstreaming
  Extremist Rhetoric}},'' vol.~9, no.~2, pp. 143--156. [Online]. Available:
  \url{https://www.degruyterbrill.com/document/doi/10.26613/jca/9.2.215/html}
\BIBentrySTDinterwordspacing

\bibitem{zhangCharacterizingAnycastFlipping2025}
\BIBentryALTinterwordspacing
X.~Zhang, S.~Lin, T.~Huang, B.~M. Maggs, K.~Schomp, and X.~Yang,
  ``Characterizing {{Anycast Flipping}}: {{Prevalence}} and {{Impact}},'' in
  \emph{Passive and {{Active Measurement}}}, ser. Lecture {{Notes}} in
  {{Computer Science}}, C.~Testart, R.~Van Rijswijk-Deij, and B.~Stiller,
  Eds.\hskip 1em plus 0.5em minus 0.4em\relax Springer Nature Switzerland, vol.
  15567, pp. 361--388. [Online]. Available:
  \url{https://link.springer.com/10.1007/978-3-031-85960-1_15}
\BIBentrySTDinterwordspacing

\bibitem{mandaEfficacyConnectAmerica2024}
\BIBentryALTinterwordspacing
H.~Manda, V.~Srinivasavaradhan, L.~Koduru, K.~Zhang, X.~Zhou, U.~Paul,
  E.~Belding, A.~Gupta, and T.~N. Narechania, ``The {{Efficacy}} of the
  {{Connect America Fund}} in {{Addressing US Internet Access Inequities}},''
  in \emph{Proceedings of the {{ACM SIGCOMM}} 2024 {{Conference}}}, ser. {{ACM
  SIGCOMM}} '24.\hskip 1em plus 0.5em minus 0.4em\relax Association for
  Computing Machinery, pp. 484--505. [Online]. Available:
  \url{https://dl.acm.org/doi/10.1145/3651890.3672272}
\BIBentrySTDinterwordspacing

\bibitem{paulDecodingDivideAnalyzing2023}
\BIBentryALTinterwordspacing
U.~Paul, V.~Gunasekaran, J.~Liu, T.~N. Narechania, A.~Gupta, and E.~Belding,
  ``Decoding the {{Divide}}: {{Analyzing Disparities}} in {{Broadband Plans
  Offered}} by {{Major US ISPs}},'' in \emph{Proceedings of the {{ACM SIGCOMM}}
  2023 {{Conference}}}.\hskip 1em plus 0.5em minus 0.4em\relax ACM, pp.
  578--591. [Online]. Available:
  \url{https://dl.acm.org/doi/10.1145/3603269.3604831}
\BIBentrySTDinterwordspacing

\bibitem{chungTunnelingTransparencyLargeScale2016}
\BIBentryALTinterwordspacing
T.~Chung, D.~Choffnes, and A.~Mislove, ``Tunneling for {{Transparency}}: {{A
  Large-Scale Analysis}} of {{End}}-to-{{End Violations}} in the
  {{Internet}},'' in \emph{Proceedings of the 2016 {{Internet Measurement
  Conference}}}.\hskip 1em plus 0.5em minus 0.4em\relax ACM, pp. 199--213.
  [Online]. Available: \url{https://dl.acm.org/doi/10.1145/2987443.2987455}
\BIBentrySTDinterwordspacing

\bibitem{Project4betaPartners}
\BIBentryALTinterwordspacing
G.~Birgile. Project 4beta {{Partners}} with {{Northwestern University
  Researchers}} to {{Explore Digital Redlining}}. Oxylabs. [Online]. Available:
  \url{https://oxylabs.io/blog/oxylabs-project4beta-partnership-northwestern-university}
\BIBentrySTDinterwordspacing

\bibitem{CarnegieMellonUniversity}
\BIBentryALTinterwordspacing
------. Carnegie {{Mellon University Researcher Joins Project}} 4β. Oxylabs.
  [Online]. Available:
  \url{https://oxylabs.io/blog/project4beta-partnership-carnegie-mellon-university-researcher}
\BIBentrySTDinterwordspacing

\bibitem{certplpolskaProxyRezydencyjneDzialanie}
\BIBentryALTinterwordspacing
{CERT Polska}. Proxy rezydencyjne – działanie, zagrożenia i sposoby
  ochrony. Baza wiedzy CERT Polska. [Online]. Available:
  \url{https://wiedza.cert.pl/odpornosc-infrastruktury/bezpieczenstwo-sieci/proxy-rezydencyjne/}
\BIBentrySTDinterwordspacing

\bibitem{iBarryResidentialProxies}
\BIBentryALTinterwordspacing
{iBarry}. Why your internet connection is more interesting than you think.
  iBarry Internet security platform. [Online]. Available:
  \url{https://www.ibarry.ch/en/safe-devices/residential-proxies/}
\BIBentrySTDinterwordspacing

\bibitem{ncscResidentialProxiesHun}
\BIBentryALTinterwordspacing
{NCSC-NL}. Residential proxies en hun grote impact op de digitale veiligheid in
  nederland. Nationaal Cyber Security Centrum. [Online]. Available:
  \url{https://www.ncsc.nl/asset-management/residential-proxies-en-hun-grote-impact-op-de-digitale-veiligheid-in-nederland}
\BIBentrySTDinterwordspacing

\bibitem{comcastlabsctrlResProxiesWhatHasnt2025}
\BIBentryALTinterwordspacing
{Comcast Threat Research Labs (CTRL)}. {{ResProxies}} – {{What Hasn}}’t
  {{Been Herd Yet}}. Comcast. [Online]. Available:
  \url{https://corporate.comcast.com/stories/resproxies-what-hasnt-been-herd-yet}
\BIBentrySTDinterwordspacing

\bibitem{japanMinPolResip}
\BIBentryALTinterwordspacing
{Ministry of Internal Affairs and Communications} and {National Police Agency}.
  Publication of “the current state of residential proxies that exploit
  household iot devices” and establishment of the residential proxy
  countermeasures alliance. Ministry of Internal Affairs and Communications.
  [Online]. Available:
  \url{https://www.soumu.go.jp/menu_news/s-news/01cyber01_02000001_00293.html}
\BIBentrySTDinterwordspacing

\end{thebibliography}
